\documentclass[a4paper,11pt]{article}
\usepackage{jheppub} 
\usepackage{lineno}

\title{\boldmath Entanglement Entropy in Bosonic $\mathrm{BCFT}_2$}

\author{Yongbin Du}
\affiliation{School of Physics and Astronomy, Sun Yat-sen University,\\
Zhuhai 519082, China}

\emailAdd{ duyb9@mail2.sysu.edu.cn}

\abstract{We investigate the entanglement entropy of disjoint intervals in two-dimensional boundary conformal field theories (BCFTs) of a noncompact free massless scalar field with Dirichlet and Neumann boundary conditions. By employing the replica trick, Fourier decomposition, and doubling trick, we derive an analytical expression for the two-interval entanglement entropy in terms of determinants of period matrices. We then apply the single-interval results to the study of black hole radiation entropy in Jackiw–Teitelboim gravity with reflecting boundaries. We find that the radiation entropy saturates at late times under Dirichlet boundary conditions, whereas it exhibits logarithmic growth under Neumann boundary conditions. This distinction originates from the different boundary operator spectra. Nevertheless, the timescale at which the Neumann entropy becomes comparable to the black hole entropy lies parametrically beyond the Heisenberg time, suggesting that neither boundary condition leads to a compelling violation of the central dogma of black hole physics within the semiclassical regime. Finally, we compare our two-interval analytical results with numerical calculations based on the correlation matrix method in harmonic chains and find excellent agreement.}

\begin{document}
\maketitle
\flushbottom

\section{Introduction}

The notion of quantum entanglement dates back nearly a century to the seminal work of Einstein, Podolsky, and Rosen, who questioned the completeness of quantum mechanics. Entanglement entropy, which quantifies quantum entanglement between subsystems of a pure state, has since emerged as a central subject in modern theoretical physics. For example,
in holography theories, the AdS/CFT correspondence provides a geometric approach to the computation of entanglement entropy. Ryu and Takayanagi established a correspondence between the entanglement entropy of a boundary subsystem and the area of a minimal surface
in the bulk spacetime \cite{RyuTakayanagi2006,RyuTakayanagi2006b}.
This holographic prescription was subsequently generalized
to time-dependent backgrounds \cite{HubenyRangamaniTakayanagi2007}
and extended to incorporate bulk quantum corrections
\cite{FaulknerLewkowyczMaldacena2013,EngelhardtWall2015}.
These developments not only provide a geometric approach to computing entanglement entropy but also reveal a profound connection between quantum entanglement and spacetime geometry.
Beyond its geometric aspects, entanglement entropy has
acquired increasingly profound significance in fundamental
theoretical physics. 
Since Hawking's discovery of the black hole information
paradox \cite{Hawking1975,Hawking1976}, the interplay
between gravity and quantum information has brought the
preservation of information under closed-system evolution
to the forefront of fundamental questions concerning
unitarity, predictability
\cite{BanksSusskindPeskin1984,Page1993},
and the arrow of time
\cite{Hawking1985,Maccone2009}.

Despite the simple definition of entanglement entropy in terms of the reduced density matrix, the explicit evaluation of entanglement entropy in  complex quantum systems remains a challenging task. In quantum field theory, a standard approach is the replica trick \cite{CalabreseCardy2004,CallanWilczek1994,HolzheyLarsenWilczek1994}, whereby entanglement entropy is recovered from the $n\to 1$ limit of the R\'enyi entropy, whose evaluation in turn amounts to computing the partition function on an $n$-sheeted replica manifold within the path integral formalism. This approach has proven particularly fruitful in two-dimensional conformal field theories.
In two-dimensional critical systems, conformal symmetry allows the calculation of the partition function on the replica manifold to be reformulated in terms of correlation functions of twist fields with definite scaling dimensions, thereby greatly simplifying the calculation \cite{CalabreseCardy2004,CardyCastroDoyon2008}.
Early studies of entanglement entropy primarily focused on a single interval. Extending the analysis to two disjoint intervals requires the evaluation of a four-point function of twist fields, which is not fully constrained by conformal symmetry and involves a nontrivial function of the conformal cross ratio \cite{CaraglioGliozzi2008}. Analytical results have been established for free fermions and compactified free Bosons \cite{CasiniHuerta2009,Calabrese:2009ez}. The presence of a physical boundary introduces further complications, even at the level of a single interval. For an interval adjacent to the boundary, the universal expression for entanglement entropy acquires an additive contribution associated with the boundary entropy \cite{AffleckLudwig1991,FriedanKonechny2004,Casini2016gtheorem}.
When the interval is not adjacent to the boundary, its entanglement entropy is no longer fully determined by conformal symmetry and boundary entropy, and different computational methods are required for different theories. Existing results include those for free Dirac fields \cite{MintchevTonni2021} and compactified Bosonic fields \cite{Estienne2022,Estienne2024}. Progress has also been made in recent years in the study of multi-interval entanglement entropy for Dirac fields in BCFTs \cite{Rottoli2023}.
A natural question then arises: Can an analytical expression be obtained for the entanglement entropy of two disjoint intervals in Bosonic BCFTs? In this work, we attempt to solve this challenging problem by using double trick and period matrix. We find the analytical solution of the BCFT entanglement entropy of noncompact Bosonic field.

The remainder of this paper is organized as follows. In Section~2, we develop the calculation of entanglement entropy for noncompact Bosons in BCFTs and present the main analytical results. Section~2.1 reviews the single-interval calculation in \cite{Estienne2024}, while Section~2.2 extends the analysis to two disjoint intervals. Section~3 is devoted to two applications of these results. We first investigate the radiation entropy of black holes in JT gravity with reflecting boundaries using single-interval result, examining whether its time evolution is consistent with the central dogma of black hole physics \cite{Almheiri:2020cfm}. We then apply our two-interval formula to lattice systems and benchmark our analytical predictions against correlation matrix computations on a harmonic chain, providing an independent check of our derivation.

\section{Entanglement entropy in \texorpdfstring{BCFT$_2$}{BCFT2}}
In this section, we investigate the computation of entanglement entropy in a BCFT$_{2}$ of a noncompact Bosonic field. We first review the essential steps of the single-interval calculation in Ref.~\cite{Estienne2024}, and then generalize this approach to two disjoint intervals, providing a complete derivation. 

\subsection{Single interval}
\paragraph{Stage 1: Reduction to twist field correlation functions}

\begin{figure}[htbp]
    \centering
    \includegraphics[width=0.6\textwidth]{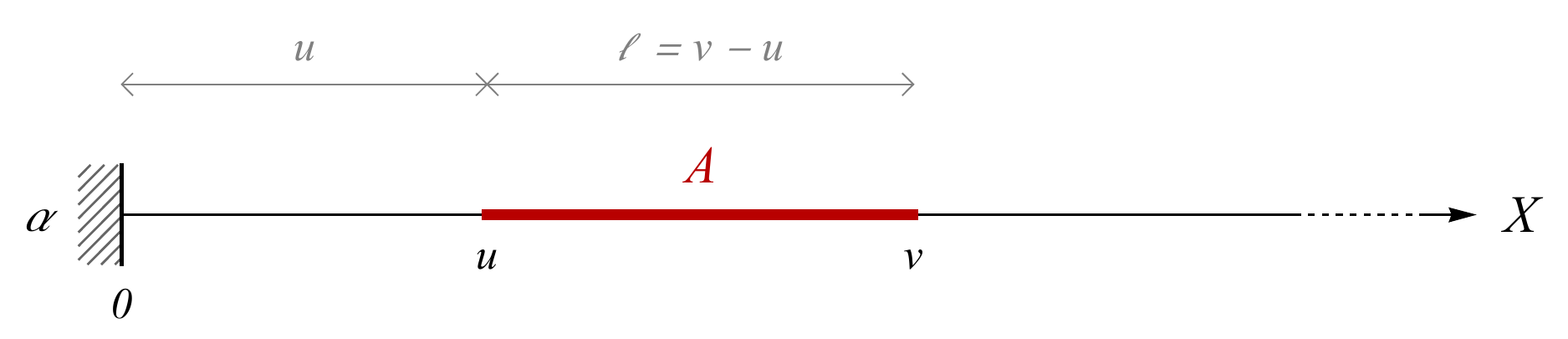}
    \caption{A single interval $A=[u,v]$ on the half-line
    with boundary condition $\alpha$ imposed at $X=0$.}
    \label{single_interval}
\end{figure}

We consider a free massless scalar field $\phi$ on the half space $X >0$ of two-dimensional Minkowski spacetime $\mathcal{M}$ with coordinates $(T,X)$, governed by the action
\begin{equation}
S[\phi]=-\frac{1}{8\pi}\int_{\mathcal{M}}
g^{\mu\nu}\partial_\mu\phi\,\partial_\nu\phi
\sqrt{-g}\,dXdT.
\end{equation}
The theory is a conformal field theory with central charge $c=1$. The scalar field $\phi$ takes values on the entire real line $\mathbb{R}$ and is therefore noncompact. We consider two types of boundary conditions:
\begin{equation}
\begin{aligned}
\text{Dirichlet (D):}\quad &
\left.\phi\right|_{X=0}=\phi_0,
\qquad \phi_0=\text{const.},\\
\text{Neumann (N):}\quad &
\left.\partial_X\phi\right|_{X=0}=0.
\end{aligned}
\end{equation}
Owing to the shift symmetry of the bulk theory,
$\phi\to\phi+\text{const.}$, we may set $\phi_0=0$ without loss of generality in the Dirichlet case. On the lattice, the theory corresponds to a semi-infinite chain of massless harmonic oscillators, with Dirichlet and Neumann boundary conditions corresponding to fixed and free endpoints, respectively.
Throughout this paper, we label the boundary conditions by $\alpha\in\{D,N\}$, corresponding to Dirichlet and Neumann boundary conditions, respectively. For the theory defined on the half-line $X>0$, we first investigate the entanglement entropy of a single interval
\begin{equation}
A=[u,v], \qquad 0<u<v,
\end{equation}
which is disjoint from the boundary. This configuration is illustrated in Fig.~\ref{single_interval}.

The ground state can be prepared by a Euclidean path integral over an infinitely long Euclidean time interval. We introduce the complex coordinate
\begin{equation}
\zeta=X+iY,
\end{equation}
where $Y$ denotes Euclidean time. The ground state on the half-line is thus described by the right half-plane
\begin{equation}
\mathbb{H}\equiv
\{\zeta\in\mathbb{C}:\operatorname{Re}\zeta>0\},
\end{equation}
with the boundary condition $\alpha$ imposed along the boundary $\operatorname{Re}\zeta=0$. The interval $A$ lies on the real axis at $Y=0$, with $\zeta\in[u,v]$.
Denoting by $\mathcal{Z}_1$ the partition function on the right half-plane $\mathbb{H}$ and by $\rho_A$ the reduced density matrix of the interval $A$, the replica trick gives
\begin{equation}
\operatorname{Tr}\rho_A^n
=\frac{\mathcal{Z}_n}{\mathcal{Z}_1^n},
\end{equation}
where $\mathcal{Z}_n$ is the partition function on the $n$-sheeted replica manifold. The corresponding R\'enyi entropy is given by
\begin{equation}
S_A^{(n)}
\equiv\frac{1}{1-n}\log\operatorname{Tr}\rho_A^n,
\qquad n=2,3,\ldots.
\end{equation}
Upon analytically continuing the replica index $n$ to real values, the entanglement entropy is obtained by taking the limit $S_A=\lim_{n\to1}S_A^{(n)}$.

Following the standard replica construction in CFT, we reformulate the theory on the $n$-sheeted Riemann surface in terms of $n$ replica fields defined on a single sheet, with branch-point twist operators $\mathcal{T}_n(u)$ and $\mathcal{T}_n^\dagger(v)$ inserted at the endpoints of the interval. These operators implement the cyclic and inverse cyclic permutations of the replica fields, respectively:
\begin{equation}
\begin{aligned}
\mathcal{T}_n(u):\quad &\phi_j\to\phi_{j+1},\\\mathcal{T}_n^\dagger(v):\quad &\phi_j\to\phi_{j-1}.
\end{aligned}
\end{equation}
The twist operators are spinless primary fields with scaling dimensions $\Delta_n=h_n+\bar{h}_n$ given by
\begin{equation}
\Delta_n=
\frac{1}{12}\left(n-\frac{1}{n}\right),
\qquad
h_n=\bar{h}_n=\frac{\Delta_n}{2}.
\end{equation}
Consequently, the calculation of the partition function ratio can be reduced to that of the correlation function of the twist fields \cite{Estienne2024}
\begin{equation}\label{twist}
M_{A;\alpha}^{(n)}
=\operatorname{Tr}\rho_A^n
=C_n^2\epsilon^{2\Delta_n}
\left\langle
\mathcal{T}_n(u)\mathcal{T}_n^\dagger(v)
\right\rangle_{\mathbb{H}}^{(\alpha)},
\end{equation}
where $\epsilon$ is the UV cutoff 
spacing and $C_n$ is a nonuniversal normalization constant.

Following Ref.~\cite{Estienne2024}, we simplify the calculation by conformally mapping the right half-plane $\mathbb{H}$ onto the unit disk $\mathbb{D}\equiv\{z\in\mathbb{C}:|z|<1\}$ 
via the M\"obius transformation
\begin{equation}
z(\zeta)=\frac{\zeta-u}{\zeta+u}.
\end{equation}
This transformation maps the boundary of $\mathbb{H}$ onto the unit circle and sends the two branch points to
\begin{equation}
z(u)=0,\qquad
z(v)=x\equiv\frac{v-u}{v+u}\in(0,1).
\end{equation}

Thus, the calculation of the single-interval entanglement entropy boils down to evaluating the two-point function of twist fields on the unit disk $\left\langle
\mathcal{T}_n(0)\mathcal{T}_n^\dagger(x)
\right\rangle_{\mathbb{D}}^{(\alpha)}$.
Conformal symmetry allows us to constrain the general form of this correlation function.
We introduce the cross ratio
\begin{equation}
r\equiv x^2=\left(\frac{v-u}{v+u}\right)^2.
\end{equation}
The two-point function of the twist fields on the unit disk is constrained by conformal symmetry and the operator product expansion (OPE).
First, the rotation $z\to e^{i\theta}z$ leaves both the unit disk $\mathbb{D}$ and the origin invariant, implying that the two-point function depends only on $|x|^2$. Moreover, an arbitrary pair of points in the disk can be mapped to $(0,x)$ by a M\"obius transformation. Thus, $|x|^2$ is the only independent conformal invariant.
It is convenient to parametrize the two-point function by extracting the power-law factors associated with the bulk and bulk-to-boundary OPE limits
\begin{equation}
\left\langle
\mathcal{T}_n(0)\mathcal{T}_n^\dagger(x)
\right\rangle_{\mathbb{D}}^{(\alpha)}=
\frac{\mathcal{F}_n^{(\alpha)}(|x|^2)}
{\left[|x|^2(1-|x|^2)\right]^{\Delta_n}}.\label{F function}
\end{equation}
Here, $\mathcal{F}_n^{(\alpha)}$ is a scaling function that depends on the specific field theory and the boundary condition $\alpha$. In the noncompact bosonic theory, the continuous operator spectrum may give rise to additional logarithmic corrections in the OPE limits, which are encoded in this scaling function.
Equivalently, the unit disk with branch-point twist operator insertions can be described by an $n$-sheeted replica surface $\mathcal{D}_n$, constructed by cyclically gluing $n$ copies of the unit disk $\mathbb{D}$ along the branch cut $(0,x)$. The scalar field is then defined on the resulting replica surface $\mathcal{D}_n$.

\paragraph{Stage 2: Fourier transformation}
The noncompact scalar field $\phi$ takes values in $\mathbb{R}$ and is required to be single-valued on the replica surface $\mathcal{D}_n$. Let $\phi_j$ denote the scalar field on the $j$-th sheet. We introduce the discrete Fourier transformation
\begin{equation}
\widetilde{\phi}_k
=\frac{1}{\sqrt{n}}\sum_{j=1}^{n}
e^{2\pi i k j/n}\phi_j,
\qquad k=1,\ldots,n.
\end{equation}
In terms of the Fourier modes $\widetilde{\phi}_k$, the action and the gluing conditions become diagonal in the Fourier index. The original cyclic gluing conditions along the branch cut are consequently translated into multiplicative monodromy conditions. In particular, the cyclic permutation $\phi_j\to\phi_{j+1}$ induces the transformation
$\widetilde{\phi}_k\to e^{-2\pi i k/n}\widetilde{\phi}_k$.
Thus, upon counterclockwise encirclement of the branch point at the origin, we have
\begin{equation}
\widetilde{\phi}_k(e^{2\pi i}z,e^{-2\pi i}\bar{z})
=e^{-2\pi i k/n}\widetilde{\phi}_k(z,\bar{z}),
\end{equation}
whereas encircling the other branch point at $x$ yields the complex conjugate phase. For the nontrivial monodromy sectors, we introduce the parameter
\begin{equation}
a\equiv\frac{k}{n}\in(0,1),
\qquad k=1,\ldots,n-1.
\end{equation}

For a fixed Fourier mode $k$, we denote $\widetilde{\phi}_k$ by $\Phi$. The monodromy of $\Phi$ around the origin is implemented by the $\mathbb{Z}_n$ twist field $\mathcal{T}_a$, while the inverse monodromy around $x$ is implemented by $\mathcal{T}_a^\dagger$. Their conformal weights are given by
\begin{equation}
h_a=\bar{h}_a=\frac{1}{2}a(1-a),
\qquad
\sum_{k=1}^{n-1}h_{k/n}
=\frac{1}{12}\left(n-\frac{1}{n}\right)
=\Delta_n.
\end{equation}
To circumvent the reality constraint on the Fourier modes, we double the original real scalar theory to obtain a complex scalar field \cite{Estienne2024}. This renders the $n$ Fourier modes independent and allows the partition function of the complex theory, which is the square of that of the real theory, to factorize into contributions from the individual monodromy sectors. Since the $k=n$ sector is untwisted, its contribution cancels upon normalization, yielding
\begin{equation}\label{square patition}
\left[\left\langle\mathcal{T}_n(0)\mathcal{T}_n^\dagger(x)
\right\rangle_{\mathbb{D}}^{(\alpha)}\right]^2=
\prod_{k=1}^{n-1}
\left\langle
\mathcal{T}_{k/n}(0)
\mathcal{T}_{k/n}^{\dagger}(x)
\right\rangle_{\mathbb{D}}.
\end{equation}


For Dirichlet boundary conditions, $\phi_j=\phi_0$ on the boundary of each replica. For $k\neq n$, we have
\begin{equation}
\left.\widetilde{\phi}_k\right|_{\partial\mathbb{D}}
=\frac{\phi_0}{\sqrt{n}}
\sum_{j=1}^{n}e^{-2\pi i k j/n}=0.
\end{equation}
The twisted Fourier modes therefore satisfy homogeneous Dirichlet boundary conditions,
\begin{equation}
\left.\Phi\right|_{\partial\mathbb{D}}=0.
\end{equation}
For Neumann boundary conditions, we similarly obtain
\begin{equation}
\left.\partial_{\perp}\Phi\right|_{\partial\mathbb{D}}=0.
\end{equation}

Writing $z=R e^{i\theta}$, the radial and tangential derivatives are expressed as
\begin{equation}
R\partial_R=z\partial_z+\bar{z}\partial_{\bar{z}},
\qquad
\partial_\theta=i\left(z\partial_z-\bar{z}\partial_{\bar{z}}\right).
\end{equation}
On the unit circle, the Dirichlet condition implies $\partial_\theta\Phi=0$, whereas the Neumann condition requires $R\partial_R\Phi=0$. Both conditions can therefore be expressed in a unified form as
\begin{equation}
z\partial_z\Phi
=\pm\bar{z}\partial_{\bar{z}}\Phi,
\qquad |z|=1,
\end{equation}
where the upper and lower signs correspond to Dirichlet and Neumann boundary conditions, respectively.

\paragraph{Stage 3: Reduction to Green functions}
The Fourier decomposition reduces the calculation of the twist field correlation function on the disk to that of the two-point function
\begin{equation}
    \left\langle \mathcal{T}_a(0)
    \mathcal{T}_a^\dagger(x)\right\rangle_{\mathbb{D}}
\end{equation}
in each decoupled complex scalar sector labeled by $a=k/n$. To evaluate this correlator, we proceed by constructing the corresponding Green function.
Now we insert the holomorphic stress tensor $T(z)$ of the complex scalar field $\Phi$ into the two-point function. As $z\to x$, the OPE between $T(z)$ and the primary twist field $\mathcal{T}_a^\dagger(x)$ is given by
\begin{equation}
    T(z)\mathcal{T}_a^\dagger(x)
    \sim
    \frac{h_a\mathcal{T}_a^\dagger(x)}{(z-x)^2}
    +\frac{\partial_x\mathcal{T}_a^\dagger(x)}{z-x}
    +\cdots,
\end{equation}
It follows that
\begin{equation}
    \partial_x\log
    \left\langle
        \mathcal{T}_a(0)\mathcal{T}_a^\dagger(x)
    \right\rangle_{\mathbb{D}}
    =
    \underset{z\to x}{\operatorname{Res}}
    \frac{
        \left\langle
            T(z)\mathcal{T}_a(0)\mathcal{T}_a^\dagger(x)
        \right\rangle_{\mathbb{D}}
    }{
        \left\langle
            \mathcal{T}_a(0)\mathcal{T}_a^\dagger(x)
        \right\rangle_{\mathbb{D}}
    }.
\end{equation}

Therefore, the key to evaluating the correlation function on the disk is to determine the expectation value of the stress tensor in the presence of the twist fields.
For notational simplicity, we write $\Phi(z)$ instead of 
$\Phi(z,\bar{z})$, although $\Phi$ is not a holomorphic field.
For $|z|,|w|\leq 1$, we define the Green functions
\begin{align}
    G_a(z,w)
    &=
    \frac{
        \left\langle
            \partial_z\Phi(z)\partial_w\bar{\Phi}(w)
            \mathcal{T}_a(0)\mathcal{T}_a^\dagger(x)
        \right\rangle_{\mathbb{D}}
    }{
        \left\langle
            \mathcal{T}_a(0)\mathcal{T}_a^\dagger(x)
        \right\rangle_{\mathbb{D}}
    },\\
    H_a(z,w)
    &=
    \frac{
        \left\langle
            \partial_{\bar{z}}\Phi(z)\partial_w\bar{\Phi}(w)
            \mathcal{T}_a(0)\mathcal{T}_a^\dagger(x)
        \right\rangle_{\mathbb{D}}
    }{
        \left\langle
            \mathcal{T}_a(0)\mathcal{T}_a^\dagger(x)
        \right\rangle_{\mathbb{D}}
    }.
\end{align}
Away from singularities, $G_a(z,w)$ is holomorphic in both 
$z$ and $w$, whereas $H_a(z,w)$ is antiholomorphic in $z$ 
and holomorphic in $w$. Here, $\bar{\Phi}$ denotes the 
complex conjugate of $\Phi$. We adopt the normalization
\begin{equation}
    \partial_z\Phi(z)\partial_w\bar{\Phi}(w)
    =
    -\frac{2}{(z-w)^2}
    +\text{regular terms},
\end{equation}
The corresponding holomorphic stress tensor is given by
\begin{equation}
    T(z)
    =
    -\frac{1}{2}:\partial_z\Phi\partial_z\bar{\Phi}:
    =
    -\lim_{w\to z}
    \left[
        \frac{\partial_z\Phi(z)\partial_w\bar{\Phi}(w)}{2}
        +\frac{1}{(z-w)^2}
    \right],
\end{equation}
with central charge $c=2$, corresponding to two real 
scalar fields. Consequently, we obtain
\begin{equation}
    \frac{
        \left\langle
            T(z)\mathcal{T}_a(0)\mathcal{T}_a^\dagger(x)
        \right\rangle_{\mathbb{D}}
    }{
        \left\langle
            \mathcal{T}_a(0)\mathcal{T}_a^\dagger(x)
        \right\rangle_{\mathbb{D}}
    }
    =
    -\frac{1}{2}\lim_{w\to z}
    \left[
        G_a(z,w)+\frac{2}{(z-w)^2}
    \right].
\end{equation}
The calculation of the stress-tensor expectation value is ultimately reduced to determining the correlation function $G_a(z,w)$ constructed above.

\paragraph{Stage 4: Results for the entanglement entropy}
The construction of the Green function is technically involved and relies on the geometry of the underlying Riemann surface. The crucial ingredient in the calculation of the Green function in Ref.~\cite{Estienne2024} is the doubling trick. Reflecting the disk $\mathbb{D}$ across its boundary $|z|=1$ extends the disk with a single branch cut to a sphere with two branch cuts and four corresponding twist-field insertions. When applied to the $n$-sheeted replica disk $\mathbb{D}_n$, this procedure produces the doubled Riemann surface $D(\mathbb{D}_n)$, which reduces to a genus-one torus for $n=2$. For general $n$, the genus of the doubled surface is $n-1$. The advantage of this construction is that it allows the Green function to be determined from the global geometric properties of the doubled surface, ultimately yielding the twist-field correlator in the original boundary theory. For details see \cite{Estienne2024}, and this method will be elaborated upon and employed in the two-interval calculation in the next subsection. We simply quote the resulting expression for a single interval
\begin{equation}
\begin{aligned}
    G_a(z,w)
    ={}& -2f_a(z)f_{1-a}(w)
    \left[
        a\frac{z(z-1/\bar{x})(w-x)}{(z-w)^2}
    \right.\\
    &\left.
        +(1-a)\frac{w(w-1/\bar{x})(z-x)}{(z-w)^2}
        +A_a(x)
    \right].
\end{aligned}
\end{equation}
where
\begin{equation}
\begin{aligned}
    A_a(x)
    &=-x(x-1/\bar{x})\partial_x
    \log E_a^{(\alpha)}(x),\\
    E_a^{(\alpha)}(x)
    &\equiv
    \begin{cases}
        F_a(1-|x|^2), & \alpha=\mathrm{D},\\
        F_a(|x|^2), & \alpha=\mathrm{N}.
    \end{cases}
\end{aligned}
\end{equation}
Here, $1/\bar{x}$ is the mirror image of $x$ with respect to the unit circle in the doubling trick and $F_a(y) = _2F_1(a, 1-a; 1; y)$ is Gauss hypergeometric function. So we have
\begin{equation}
    \left\langle
        \mathcal{T}_a(0)\mathcal{T}_a^\dagger(x)
    \right\rangle_{\mathbb{D}}^{(\alpha)}
    =
    \frac{c_a}{
        \left[|x|^2(1-|x|^2)\right]^{2h_a}
        E_a^{(\alpha)}(x)
    },
    \qquad
    h_a=\frac{1}{2}a(1-a),
\end{equation}
where $c_a$ is an integration constant that fixes the normalization.

Substituting the resulting twist-field correlators into the squared partition function ratio \eqref{square patition} and taking the square root, we can combine the contributions from all Fourier modes. 
The normalized replica partition function then takes the form
\begin{equation}
    \frac{\mathcal{Z}_n(x)}{\mathcal{Z}_1^n}
    \propto
    \frac{1}{
        \mathcal{P}(x)^{\Delta_n}E_n^{(\alpha)}(x)
    },
\end{equation}
with
\begin{equation}
    \mathcal{P}(x)\equiv |x|^2(1-|x|^2),
    \qquad
    E_n^{(\alpha)}(x)
    \equiv
    \sqrt{\prod_{k=1}^{n-1}E_{k/n}^{(\alpha)}(x)}.
\end{equation}

Comparing it with \eqref{F function}, the resulting nonuniversal functions for Dirichlet and Neumann boundary conditions are given by
\begin{equation}
    \widetilde{\mathcal{F}}_n^{(\mathrm{D})}(r)
    =
    \frac{1}{
        \sqrt{\prod_{k=1}^{n-1}F_{k/n}(1-r)}
    },
    \qquad
    \widetilde{\mathcal{F}}_n^{(\mathrm{N})}(r)
    =
    \frac{1}{
        \sqrt{\prod_{k=1}^{n-1}F_{k/n}(r)}
    }.\label{FDN}
\end{equation}
The tilde denotes an undetermined overall normalization $\mathcal{F}_{n}^{(\alpha)}(x^2)=K_n^{(\alpha)}\widetilde{\mathcal{F}}_n^{(\alpha)}(x^2)$. 
The determination of this normalization factor is complicated. In Ref.~\cite{Estienne2024}, it was found that
\begin{equation}
    K_n^{(\mathrm{D})}=K_n^{(\mathrm{N})}=1.
\end{equation}
Therefore, we finally obtain
\begin{equation}
    \left\langle
        \mathcal{T}_n(0)\mathcal{T}_n^\dagger(x)
    \right\rangle_{\mathbb{D}}^{(\alpha)}
    =
    \frac{
        \widetilde{\mathcal{F}}_n^{(\alpha)}(x^2)
    }{
        [x^2(1-x^2)]^{\Delta_n}
    }.
\end{equation}
The corresponding replica moment is given by
\begin{equation}
    M_{A;\alpha}^{(n)}
    \equiv \operatorname{Tr}\rho_A^n
    =
    \frac{C_n^2}{\mathcal{P}(u,v)^{\Delta_n}}
    \widetilde{\mathcal{F}}_n^{(\alpha)}(r),\label{singleintervalresult}
\end{equation}
where
\begin{equation}
    \mathcal{P}(u,v)
    =\frac{4uv(v-u)^2}{\epsilon^2(u+v)^2},
    \qquad
    r=\left(\frac{v-u}{v+u}\right)^2.
\end{equation}
Substituting the above result into the definition of the R\'enyi entropy, we obtain
\begin{equation}
    S_{A;\alpha}^{(n)}
    =
    \frac{\Delta_n}{n-1}\log\mathcal{P}(u,v)
    -\frac{2\log C_n}{n-1}
    +\frac{1}{2(n-1)}
    \sum_{k=1}^{n-1}\log F_{k/n}(y_\alpha),
\end{equation}
where we define $y_{\mathrm{D}}\equiv 1-r$, $y_{\mathrm{N}}\equiv r$.
The analytic continuation of the R\'enyi entropy can be performed using the Abel--Plana formula. Taking the replica limit $n\to 1$, we arrive at the entanglement entropy
\begin{equation}
S_{A;\alpha}
=\widetilde{S}_{A;\alpha}+S_{\mathrm{zero}}^{(\alpha)},
\end{equation}
\begin{equation}
\widetilde{S}_{A;\alpha}
=\frac{1}{6}\log \mathcal{P}(u,v)
-\frac{1}{2}\mathcal{D}_1'(y_\alpha)
+2C_1',
\qquad
S_{\mathrm{zero}}^{(\mathrm{D})}=0.
\end{equation}
where the boundary-condition-dependent contribution is encoded in
\begin{equation}
    \mathcal{D}_1'(y)
    =
    -2\pi\int_0^\infty
    \frac{s\,\operatorname{Im}\log F_{is}(y)}
    {\sinh^2(\pi s)}\,ds,
\end{equation}
and
\begin{equation}
    C_1'
    \equiv
    -\lim_{n\to 1}\frac{\log C_n}{n-1}
\end{equation}
is a nonuniversal normalization constant. $S_{\mathrm{zero}}^{(\alpha)}$ denotes the zero-mode contribution, which will be discussed in the next subsection.

\subsection{Two intervals}
\begin{figure}[htbp]
    \centering
    \includegraphics[width=0.6\textwidth]{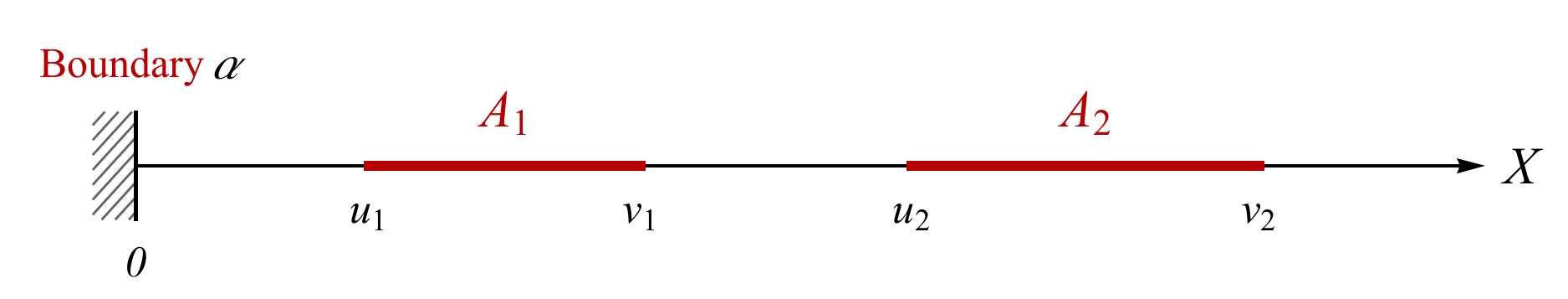}
    \caption{Two disjoint intervals $A=[u_1,v_1]\cup[u_2,v_2]$ on the half-line
    with boundary condition $\alpha$ imposed at $X=0$.}
    \label{two_intervals}
\end{figure}

\paragraph{Stage 1: Reduction to twist field correlation functions}
In this subsection, we derive the explicit expression for the entanglement entropy of two intervals in a BCFT$_{2}$ of a non-compact scalar field. Unlike the setup considered in the previous section, the subsystem now consists of two disjoint intervals as shown in Fig.~ \ref{two_intervals},
\begin{equation}
\begin{aligned}
&A=A_1\cup A_2,\qquad A_1=[u_1,v_1],\qquad A_2=[u_2,v_2],\\
&0<u_1<v_1<u_2<v_2,\qquad
\ell_m\equiv v_m-u_m\quad (m=1,2).
\end{aligned}
\end{equation}

As in the single-interval case, we introduce the complex coordinate $\zeta=X+\mathrm{i}Y$, in terms of which the ground state geometry is represented by the right half-plane
$\mathbb{H}=\{\zeta\in\mathbb{C}\mid\operatorname{Re}\zeta>0\}$,
with the imaginary axis as its boundary. Both intervals lie on the positive real axis. Then, we construct the $n$-sheeted replica Euclidean surface $\mathbb{H}_{n}$ by cutting $n$ copies of the right half-plane along both $A_1$ and $A_2$ and cyclically gluing them according to $j\to j+1$. Denoting the partition function on the resulting replica surface by $\mathcal{Z}_n$, we have
\begin{equation}
\mathrm{Tr}\,\rho_A^n=\frac{\mathcal{Z}_n}{\mathcal{Z}_1^n}.
\end{equation}

Equivalently, the replica construction can be formulated in terms of twist fields inserted at the four interval endpoints, with $\mathcal{T}_n$ at $u_1$ and $u_2$, and $\mathcal{T}_n^\dagger$ at $v_1$ and $v_2$. Their scaling dimension is given by
\begin{equation}
\Delta_n=\frac{1}{12}\left(n-\frac{1}{n}\right).
\end{equation}
The $n$-th moment of the reduced density matrix is expressed as
\begin{equation}
M_{A;\alpha}^{(n)}
=\mathrm{Tr}\,\rho_A^n
=C_n^4\epsilon^{4\Delta_n}
\left\langle
\mathcal{T}_n(u_1)
\mathcal{T}_n^\dagger(v_1)
\mathcal{T}_n(u_2)
\mathcal{T}_n^\dagger(v_2)
\right\rangle_{\mathbb{H},\alpha}.\label{Mn}
\end{equation}
Here, $C_n$ is the same local normalization constant as in the single-interval case and $\epsilon$ is the ultraviolet cutoff. Thus, the calculation of entanglement entropy boils down to the evaluation of a four-point twist field correlator on the right half-plane..

\paragraph{Stage 2: Fourier transformation}
Originally, the free scalar field $\phi$ takes values in $\mathbb{R}$ and is single-valued on the replica surface. This requires that, when applying the replica trick, the field values match at the interfaces between different replica sheets, thereby gluing the fields on individual sheets into a single field configuration. 
This field configuration is equivalent to a theory on a single sheet with twist-operator insertions. In the surface with twist fields, the $n$ scalar field copies on the single-sheeted manifold are coupled to one another, but can be decoupled by an appropriate transformation, since the path integral is purely Gaussian. 
Denoting the scalar field on the $j$-th replica sheet by $\phi_j$, we perform a discrete Fourier transformation,
\begin{equation}
\widetilde{\phi}_k
=\frac{1}{\sqrt{n}}\sum_{j=1}^{n}
e^{2\pi\mathrm{i}kj/n}\phi_j,
\qquad k=1,\ldots,n.
\end{equation}
The action is diagonal in the Fourier index $k$, so that different Fourier sectors are dynamically decoupled. For a real scalar field, however, the Fourier modes satisfy the reality condition
$\widetilde{\phi}_{n-k}=\widetilde{\phi}_k^*$
for $1\leq k\leq n-1$.

The original coupling between the replica sheets is now encoded in the gluing conditions across the branch cuts. Crossing a branch cut from the $j$-th sheet to the $(j+1)$-th sheet induces the transformation $\phi_j\to\phi_{j+1}$, which translates into
\begin{equation}
\widetilde{\phi}_k\to
e^{-2\pi\mathrm{i}k/n}\widetilde{\phi}_k.
\end{equation}
The $k=n$ mode is unaffected by the twist. For the remaining modes, we introduce $a\equiv k/n\in(0,1)$.
For a fixed Fourier sector, we denote the corresponding mode $\widetilde{\phi}_k$ by $\Phi$. The monodromies of $\Phi$ around $u_m$ and $v_m$ are mutually complex conjugate and are implemented by the $\mathbb{Z}_n$ twist fields $\mathcal{T}_a$ and $\mathcal{T}_a^\dagger$, inserted at $u_m$ and $v_m$, respectively. The holomorphic conformal weight of the corresponding complex-field twist operator is
\begin{equation}
h_a=\frac{1}{2}a(1-a),
\end{equation}
and we also have
\begin{equation}
\sum_{k=1}^{n-1}h_{k/n}
=\frac{1}{12}\left(n-\frac{1}{n}\right)
=\Delta_n.
\end{equation}

As in the single-interval case, we replace the real scalar field on each replica sheet with a complex scalar field, which is equivalent to considering two independent copies of the real scalar theory. The $n$ Fourier modes are then independent complex fields, and the partition function of the complex theory is the square of that of the real theory
\begin{equation}
\left[\frac{{Z}_n}{{Z}_1^n}\right]^2
=C_{n}^8\epsilon^{8\Delta_{n}}\prod_{k=1}^{n-1}\mathcal{Z}_{k/n},
\qquad
\mathcal{Z}_a\equiv
\left\langle
\mathcal{T}_a(u_1)
\mathcal{T}_a^\dagger(v_1)
\mathcal{T}_a(u_2)
\mathcal{T}_a^\dagger(v_2)
\right\rangle_{\mathbb{H},\alpha}.\label{patitionsquare}
\end{equation}
Our next task is to fix $a=k/n$ and calculate $\mathcal{Z}_a$ as a function of the four interval endpoints.

\paragraph{Stage 3: Reduction to Green functions}
To calculate the partition function of each individual mode, we use the OPE as well as the Ward identities. Since each twist operator carries both holomorphic and antiholomorphic conformal weights, both sectors must be taken into account when considering the OPE with the stress tensor
\begin{align}
T(z)\mathcal{O}(\zeta,\bar{\zeta})
&\sim \frac{h_{\mathcal{O}}\mathcal{O}}{(z-\zeta)^2}
+\frac{\partial_{\zeta}\mathcal{O}}{z-\zeta},\\
\bar{T}(\bar{z})\mathcal{O}(\zeta,\bar{\zeta})
&\sim \frac{\bar{h}_{\mathcal{O}}\mathcal{O}}{(\bar{z}-\bar{\zeta})^2}
+\frac{\partial_{\bar{\zeta}}\mathcal{O}}{\bar{z}-\bar{\zeta}}.
\end{align}
According to the Ward identities, for a physical endpoint $x$ on the real axis, we have
\begin{equation}
\frac{d}{dx}\log Z_a
=
\underset{z=x}{\operatorname{Res}}\langle T(z)\rangle_a
+
\underset{\bar{z}=x}{\operatorname{Res}}\langle \bar{T}(\bar{z})\rangle_a.
\end{equation}
The calculation of the partition function is thus reduced to evaluating the residues of the holomorphic and antiholomorphic stress-tensor expectation values.
The stress tensor of a free complex scalar field is given by
\begin{equation}
T(z)=-\frac{1}{2}:\partial_z\Phi(z)\partial_z\bar{\Phi}(z):.
\end{equation}
This allows us to recast the problem of determining the stress-tensor expectation values in terms of the following derivative Green functions on the half-plane $\mathbb{H}$. We define
\begin{align}
G_a(z,w)
=\frac{\langle\partial_z\Phi(z)
\partial_w\bar{\Phi}(w)\cdots\rangle
}{\langle\cdots\rangle},
\end{align}
where the ellipses represent the twist-operator insertions.
In the absence of divergences, the stress-tensor expectation value could be obtained directly from the limit $w\to z$ of the derivative Green function $G_a(z,w)$. However, we know 
\begin{equation}
\partial_z\Phi(z)\partial_w\overline{\Phi}(w)
\sim -\frac{2}{(z-w)^2}.
\end{equation}
Therefore, the normal-ordered product is given by
\begin{equation}
\begin{aligned}
:\partial_z\Phi(z)\partial_z\overline{\Phi}(z):=\lim_{w\to z}
\left[\partial_z\Phi(z)\partial_w\overline{\Phi}(w)+\frac{2}{(z-w)^2}\right].
\end{aligned}
\end{equation}
Consequently, the stress-tensor expectation value is obtained as
\begin{equation}
\langle T(z)\rangle_a=-\frac{1}{2}\lim_{w\to z}
\left[G_a(z,w)+\frac{2}{(z-w)^2}\right].
\end{equation}
The antiholomorphic component can be expressed in the same manner:
\begin{equation}
\langle\overline{T}(\bar{z})\rangle_a
=
-\frac{1}{2}\lim_{w\to z}
\left[
\overline{G}_a(z,w)
+\frac{2}{(\bar{z}-\bar{w})^2}
\right],
\end{equation}
where
\begin{equation}
\overline{G}_a(z,w)
=\left\langle\bar{\partial}\Phi_a(z)
\bar{\partial}\overline{\Phi}_a(w)\right\rangle_a.
\end{equation}
In the absence of a boundary, the holomorphic and antiholomorphic components of the stress tensor can be treated separately. The presence of a boundary, however, relates these two components. For a free scalar field, the Neumann and Dirichlet boundary conditions on the imaginary axis can be expressed in a unified form as
\begin{equation}
\partial\Phi_a=s\bar{\partial}\Phi_a,
\qquad
s=\begin{cases}-1, & \mathrm{NBC},\\
+1, & \mathrm{DBC}.
\end{cases}
\end{equation}
Let us now consider the Green function $G_a(z,w)$, keeping $w$ fixed in the right half-plane while allowing $z$ to approach the imaginary axis. When $z$ reaches the boundary, the boundary condition implies
\begin{equation}
\begin{aligned}
G_a(z,w)=\left\langle
\partial\Phi_a(z)\partial\overline{\Phi}_a(w)
\right\rangle_a=s\left\langle
\bar{\partial}\Phi_a(z)\partial\overline{\Phi}_a(w)
\right\rangle_a.
\end{aligned}
\end{equation}
The right-hand side naturally motivates the introduction of a mixed Green function,
\begin{equation}
H_a(z,w)=\left\langle\bar{\partial}\Phi_a(z)\partial\overline{\Phi}_a(w)\right\rangle_a.
\end{equation}
Consequently, the two Green functions are related on the boundary by
\begin{equation}
G_a(z,w)=sH_a(z,w),
\qquad \operatorname{Re}z=0.
\end{equation}
We can therefore construct a unified Green function on the entire complex plane:
\begin{equation}
\widehat{G}_a(z,w)
=
\begin{cases}
G_a(z,w), & \operatorname{Re}z>0,\\
sH_a(\sigma(z),w), & \operatorname{Re}z<0,
\end{cases}
\end{equation}
where $\sigma(z)=-\bar{z}$ denotes the reflection across the imaginary axis. 
By performing the analogous analytic continuation in the second argument $w$, we finally obtain the unified Green function
\begin{equation}
\widehat{G}_a(z,w)=\begin{cases}
G_a(z,w), & z\in Right,\ w\in Right,\\
sH_a(\sigma(z),w), & z\in Left,\ w\in Right,\\
sK_a(z,\sigma(w)), & z\in Right,\ w\in Left,\\
\overline{G}_a(\sigma(z),\sigma(w)), 
& z\in Left,\ w\in Left,
\end{cases}
\end{equation}
where 
$K_a(z,w)=\left\langle\partial\Phi_a(z)\bar{\partial}\overline{\Phi}_a(w)\right\rangle_a$. The sign factor in the last case is unity since $s^2=1$.
Thus, the Green function $\overline{G}_a$, which is required to calculate the antiholomorphic stress-tensor expectation value, is already incorporated into the unified Green function on the left half-plane.
By defining the unified stress-tensor expectation value on the complex plane as
\begin{equation}
\langle\widehat{T}(z)\rangle_a=-\frac{1}{2}\lim_{w\to z}
\left[\widehat{G}_a(z,w)+\frac{2}{(z-w)^2}\right],
\end{equation}
we obtain
\begin{equation}
\langle\widehat{T}(z)\rangle_a=\begin{cases}
\langle T(z)\rangle_a,
& \operatorname{Re}z>0,\\
\langle\overline{T}(-z)\rangle_a,
& \operatorname{Re}z<0.
\end{cases}
\end{equation}
Since $\underset{\bar{z}=x}{\operatorname{Res}}
\langle\overline{T}(\bar{z})\rangle_a=-\underset{z=-x}{\operatorname{Res}}\langle\widehat{T}(z)\rangle_a$,
 the calculation of the residues of the stress-tensor expectation values on the half-plane can be reformulated as the calculation of a unified stress-tensor expectation value analytically continued to the entire complex plane. This is the doubling trick \cite{Cardy1984,Estienne2024}. For notational simplicity, we henceforth omit the hats denoting the analytically continued quantities.

\begin{figure}[htbp]
    \centering
    \includegraphics[width=0.95\textwidth]{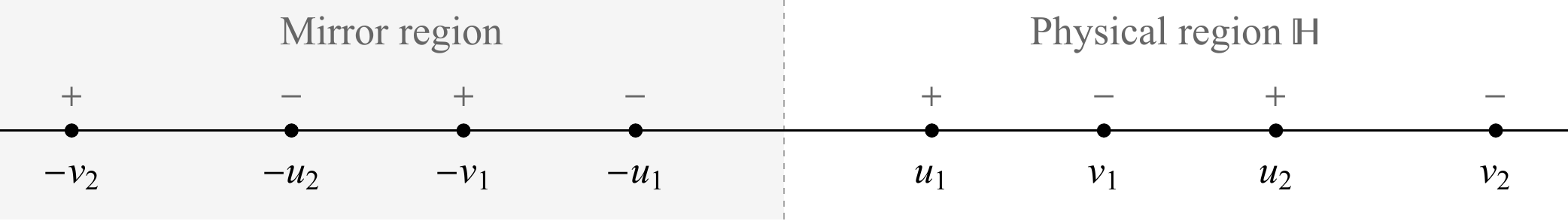}
    \caption{The eight twist-field insertion points on the doubled plane: the four original interval endpoints (right) and their mirror images (left). The symbols $+$ and $-$ denote twist fields $\mathcal{T}_a$ and anti-twist fields $\mathcal{T}_a^\dagger$, respectively.}
    \label{mirror}
\end{figure}

The map $\sigma$ implements the mirror reflection, while the boundary conditions allow the antiholomorphic sector to be equivalently described by a holomorphic function on the mirror half-plane.
All the reflected points remain finite and lie on the real axis, with a unit Jacobian factor under reflection. From left to right, these points are ordered as
\begin{equation}
\boldsymbol{t}=(t_1,\ldots,t_8)
=(-v_2,-u_2,-v_1,-u_1,u_1,v_1,u_2,v_2).\label{t}
\end{equation}
The reflection also exchanges the twist and anti-twist fields: the image of $u_m$ at $-u_m$ carries a twist field of type $\mathcal{T}_a^\dagger$, while the image of $v_m$ at $-v_m$ carries one of type $\mathcal{T}_a$.
According to the types of twist fields, the insertion points can be divided into two sets,
\begin{equation}
\begin{aligned}
(+):\quad \mathcal{T}_a
&:\{-v_2,-v_1,u_1,u_2\}
=\{t_1,t_3,t_5,t_7\},\\
(-):\quad \mathcal{T}_a^\dagger
&:\{-u_2,-u_1,v_1,v_2\}
=\{t_2,t_4,t_6,t_8\}.
\end{aligned}
\end{equation}
The twist and anti-twist fields thus alternate along the real axis, as illustrated in Fig.~\ref{mirror}.
We introduce an auxiliary chiral eight-point correlation function $\mathcal{Z}_a^{(\alpha)}(t_1,\ldots,t_8)$ in the doubled geometry, with the conformal block determined by the boundary condition $\alpha$. The physical four-point correlation function is recovered by imposing the mirror configuration
\begin{equation}
Z_a=
\left.
\mathcal{Z}_a^{(\alpha)}(t_1,\ldots,t_8)
\right|_{\boldsymbol{t}=\boldsymbol{t}_{\mathrm{phys}}}.
\end{equation}
$\mathcal{Z}_a$ is represented by a chiral eight-point correlation function on the full complex plane, with all eight insertion points lying on the real axis
\begin{equation}
\partial_{t_i}\log\mathcal{Z}_a
=\underset{z=t_i}{\operatorname{Res}}\,
\langle T(z)\rangle_a,
\qquad
\langle T(z)\rangle_a\equiv\frac{\left\langle T(z)\prod_{j=1}^{8}\mathcal{T}_a(t_j)\right\rangle}{\left\langle\prod_{j=1}^{8}\mathcal{T}_a(t_j)\right\rangle
}.\label{Res}
\end{equation}

When a physical endpoint $x$ ($u_m$ or $v_m$) is displaced, its mirror image $-x$ moves in the opposite direction. Consequently, the derivative with respect to the physical endpoint is given by
\begin{equation}
\frac{\mathrm{d}}{\mathrm{d}x}\log\mathcal{Z}_a=
\left(\partial_{t(x)}-\partial_{t(-x)}
\right)\log\mathcal{Z}_a.\label{chain}
\end{equation}
Once the derivatives with respect to all eight independent insertion points have been determined, the derivatives with respect to the four physical endpoints follow directly from the above equation.

\qquad
\qquad
\paragraph{Stage 4: Results for entanglement entropy}
For the sake of readability, we relegate the lengthy derivation of the Green functions to the appendix. There we get the residue of expectation of stress tensor \eqref{residueofT}.
So we obtain
\begin{equation}
    Z_a = c_a \mathcal{Z}^{(\alpha)}(a),
\end{equation}
where $c_a$ is an integration constant independent of the insertion-point positions and
\begin{equation}
    \mathcal{Z}^{(\alpha)}(a)
    \equiv
    \frac{
        \displaystyle\prod_{1\leq i<j\leq 8}
        |t_i-t_j|^{-\lambda_i\lambda_j}
    }{
        |\det W^{(\alpha)}(a)|
    }.
\end{equation}
Here $t$ are defined by \eqref{t} and $\lambda_{i}$ is 
$ (\lambda_1,\ldots,\lambda_8)= (a,1-a,a,1-a,a,1-a,a,1-a).$ 
The period matrix $W$ is constructed as in \eqref{period}, with $K_m$ and $L_m$ defined in \eqref{KM} as the vectors of period integrals along the four branch cuts and the three gaps (see Fig.~\ref{f}), respectively. Now using \eqref{patitionsquare} and \eqref{Mn} 
we finally obtain
\begin{eqnarray}
M_{A;\alpha}^{(n)}
=\mathrm{Tr}\,\rho_A^n=
    \frac{Z_n}{Z_1^n}
    =
    C_{n}^{4}\epsilon^{4\Delta_{n}}\left[
        \prod_{k=1}^{n-1}
        c_{k/n}\mathcal{Z}^{(\alpha)}(k/n)
    \right]^{1/2}.\label{twointervalsresult}
\end{eqnarray}

Next we determine the value of the integration constant $c_a$.
For a single interval, the four insertion points are
$t=(-v,-u,u,v)$, with the corresponding exponents
$(a,1-a,a,1-a)$. Setting $\epsilon=1$, the pairwise product becomes
\begin{equation}
\begin{aligned}
    \prod_{i<j}|t_i-t_j|^{-\lambda_i\lambda_j}
    = (v-u)^{-4h_a}(4uv)^{-2h_a}
    (u+v)^{-1+4h_a}
    = \frac{\mathcal{P}^{-2h_a}}{u+v},
\end{aligned}
\qquad
    \mathcal{P}=\frac{4uv(v-u)^2}{(u+v)^2}.
\end{equation}

In the single-interval case, the period matrix reduces to a $1\times 1$ matrix,
and can be evaluated
by means of the M\"obius transformation
\begin{equation}
    y=\frac{(\xi+u)(u+v)}{2u(\xi+v)},
\end{equation}
which maps $-u$, $u$, $-v$, and $v$ to $0$, $1$,
$\infty$, and $1/(1-r)$, respectively.
The resulting period integrals reduce to Euler integrals of the form
$B(a,1-a)\,{}_2F_1(a,1-a;1;\cdot)$, yielding
\begin{equation}
    W_{1\times 1}^{(\mathrm{D})}
    =\frac{F_a(1-r)}{u+v},
    \qquad
    W_{1\times 1}^{(\mathrm{N})}
    =\frac{F_a(r)}{u+v},
    \qquad
    r=\left(\frac{v-u}{v+u}\right)^2.
\end{equation}
Numerical evaluations for three configurations and four different values of $a$ confirm these expressions to 13-digit accuracy (see Section 3.2).
Consequently, we obtain
\begin{equation}
    \mathcal{Z}^{(\alpha)}(a)
    =\frac{\mathcal{P}^{-2h_a}}{F_a(y_\alpha)}.
\end{equation}
Setting $c_a=1$ and replacing the prefactor by
$C_n^2\epsilon^{2\Delta_n}$, the single-interval version of \eqref{twointervalsresult} precisely reproduces the BCFT single-interval
result in \eqref{singleintervalresult}
\begin{equation}
    \operatorname{Tr}\rho_A^n
    =\frac{C_n^2}{\mathcal{P}^{\Delta_n}}
    \prod_{k=1}^{n-1}F_{k/n}(y_\alpha)^{-1/2},
    \qquad
    y_{\mathrm{D}}=1-r,
    \quad
    y_{\mathrm{N}}=r.
\end{equation}
Therefore we always take $c_a=1$ to ensure consistency with the single-interval result.

Before obtaining the final expression for the R\'enyi entropy, we need to address the contribution of the zero mode \cite{Estienne2024,Yazdi:2016}. 
While ultraviolet divergences in entanglement entropy have been extensively studied, infrared divergences associated with zero modes have received considerably less attention. The massless scalar theory is invariant under the constant shift $\phi\to\phi+c$. When the boundary conditions preserve
this symmetry, as in the case of periodic or Neumann boundary conditions, the system admits a zero-frequency mode \cite{Yazdi:2016}.
A related infrared divergence arises on the infinite line. The zero mode behaves as a free particle and therefore has no normalizable ground state in the noncompact theory. Consequently, the vacuum state and its reduced density matrix
can only be properly defined after introducing an appropriate infrared regularization, such as a small mass, compactification of the scalar field, or a finite-volume prescription that removes or lifts the zero mode \cite{Yazdi:2016}.

In the half-line geometry, Dirichlet boundary conditions fix the field at the boundary, whereas Neumann boundary conditions preserve the shift symmetry $\phi\mapsto\phi+c$. The derivative Green functions used in our calculation are insensitive to this shift. 
Consequently, the R\'enyi entropy under Neumann boundary conditions acquires an additional geometry-independent contribution from the zero mode
\begin{equation}
    S_A^{(n)}
    =  -\frac{4\log C_n}{n-1}  -\frac{1}{2(n-1)}  \sum_{k=1}^{n-1}    \log \mathcal{Z}^{(\alpha)}\left(\frac{k}{n}\right)+ S_{\mathrm{zero}}^{(n,\alpha)},
    \qquad (\epsilon=1).
\end{equation}
Here $S_{zero}^{(n,\alpha)}$ is
\begin{equation}
S_{\mathrm{zero}}^{(n,\mathrm{N})}
=\frac{\log n}{2(n-1)}
+\frac{1}{2}\log 2
+\frac{1}{2}\log\Lambda,
\end{equation}
where $\Lambda$ is an infrared regularization parameter. Introducing a small mass $m$ as the infrared regulator, we have
\begin{equation}
\Lambda(m)
=\frac{1}{\pi}\int_0^\pi
\frac{\mathrm{d}k}
{\sqrt{m^2+4\sin^2(k/2)}}
\simeq\frac{1}{\pi}\log\frac{8}{m}.
\end{equation}
Taking the limit $n\to1$, we obtain the zero-mode contribution to the entanglement entropy,
\begin{equation}
S_{\mathrm{zero}}^{(\mathrm{N})}
=\frac{1}{2}(1+\log 2)
+\frac{1}{2}\log\Lambda.\label{SNzero}
\end{equation}
The main difficulty of analytic continuation of $n$ to noninteger values lies in the analytic continuation of the sum over the Fourier modes. For notational convenience, we define $f(a)=\log\mathcal{Z}^{(\alpha)}(a)$ and
\begin{equation}
D(n)=\sum_{k=1}^{n-1}f\left(\frac{k}{n}\right).
\end{equation}
The quantity to be evaluated is then
\begin{equation}
\lim_{n\to1}\frac{D(n)}{n-1}.
\end{equation}
The original sum is defined only for positive integer values of $n$. To evaluate the limit $n\to1$, we must first find an appropriate analytic continuation of $D(n)$ to noninteger values of $n$.
Following the analytic continuation prescription of Calabrese, Cardy, and Tonni \cite{Calabrese:2009ez}, we can express the replica limit in terms of a contour integral. Provided that $f(a)$ satisfies the appropriate analyticity, asymptotic, and endpoint conditions, we have
\begin{equation}
\lim_{n\to1}\frac{1}{n-1}
\sum_{k=1}^{n-1}f\left(\frac{k}{n}\right)
=\pi\int_0^\infty
\frac{f\left(\frac{1}{2}+is\right)}
{\cosh^2(\pi s)}\,\mathrm{d}s.
\end{equation}
By analytically continuing $n$ to real values and taking the
limit $n\to 1$, we finally obtain the entanglement entropy
\begin{equation}
    S_{A;\alpha}
    = 4C'_1
    - \frac{\pi}{2}
    \int_0^\infty
    \frac{
        \log \mathcal{Z}^{(\alpha)}
        \left(\frac{1}{2}+is;\boldsymbol{t}/\epsilon\right)
    }{
        \cosh^2(\pi s)
    }\,ds
    + S_{\mathrm{zero}}^{(\alpha)}.\label{twointervalentropy}
\end{equation}
Here, $C'_1=-\lim_{n\to 1}\log C_n/(n-1)$ and $S_{\mathrm{zero}}^{(D)}=0$. 
All the dependence on the interval endpoints is encoded in the Fourier sector function $\mathcal{Z}^{(\alpha)}$.

\section{Applications}
In this section, we apply the results for the entanglement entropy of a single interval to JT gravity to calculate the black hole radiation entropy and investigate whether the central dogma of black hole physics still holds for an AdS black hole with reflecting boundaries.
We further test our analytical expression for the two-interval entanglement entropy against correlation matrix computations on a harmonic chain obtained from lattice calculations.

\subsection{Black hole radiation entropy in JT gravity}
This part of our work follows the line of research on island calculations in eternal black hole spacetimes \cite{Hashimoto:2020cas,DuSunZhang:2026,ChengSun:2025IslandABH}.
The JT gravitational action for a spacetime of AdS radius $L$ is
\begin{equation}
\begin{aligned}
I_{\mathrm{grav}}
&= \frac{1}{16\pi G_N}
\int_{\mathcal{M}} \mathrm{d}^2x\,\sqrt{-g}
\left[\Phi_0\mathcal{R}
+\Phi\left(\mathcal{R}+2/L^2\right)\right]
\\
&\quad + \frac{1}{8\pi G_N}
\int_{\partial\mathcal{M}} \mathrm{d}u\,\sqrt{|h|}
\left[(\Phi_0+\Phi)K-\Phi/L\right].
\end{aligned}
\end{equation}
Here $\Phi_0$ is constant and $\Phi$ represent dilaton field. $G_N$ is Newton's constant, and $h$ and $K$ are determinant of the induced metric and the trace of its extrinsic curvature. The dilaton equation fixes $\mathcal{R}=-2/L^2$. Neglecting matter backreaction, the exterior solution is
\begin{equation}
\mathrm{d}s^2=-f(r)\mathrm{d}t_K^2
+\frac{\mathrm{d}r^2}{f(r)},
\qquad
f(r)=\frac{r^2-r_h^2}{L^2},
\qquad
\Phi(r)=\Phi_r\frac{r}{L},
\end{equation}
where $\Phi_r/L$ is the radial dilaton gradient. The horizon radius $r_h$ fixes the surface gravity $\kappa=r_h/L^2$, the inverse temperature $\beta=2\pi/\kappa$, and the single-sided entropy $S_{\mathrm{BH}}=[\Phi_0+\Phi(r_h)]/(4G_N)$. 
Choosing the tortoise coordinate to vanish at the AdS boundary gives
\begin{equation}
\begin{aligned}
\sigma=r_*&=\frac{1}{2\kappa}
\log\frac{r-r_h}{r+r_h},
\qquad
r=-r_h\coth(\kappa\sigma),
\\
\mathrm{d}s^2
&=\frac{L^2\kappa^2}{\sinh^2(\kappa\sigma)}
\left(-\mathrm{d}t_K^2+\mathrm{d}\sigma^2\right),
\qquad -\infty<\sigma<0.
\end{aligned}
\end{equation}

We minimally couple the noncompact massless real scalar of 
section 2.1 ($c=1$) and impose either 
$\phi|_{\sigma=0}=0$ (Dirichlet) or 
$\partial_\sigma\phi|_{\sigma=0}=0$ (Neumann) at both 
timelike boundaries. The energy flux through either boundary 
vanishes. The half-disk path integral prepares the two-sided 
Hartle--Hawking state. For $\tau\sim\tau+\beta$, the Euclidean geometry is the disk $|w|<1$ with metric
\begin{equation}
w=e^{\kappa(\sigma+i\tau)},
\qquad
\mathrm{d}s_E^2=
\frac{4L^2\,\mathrm{d}w\,\mathrm{d}\bar{w}}
{(1-w\bar{w})^2}.
\end{equation}
The horizon lies at the center, and the reflecting boundary 
is the unit circle. Thus, the two boundaries of the black hole exterior are mapped onto a single boundary of the disk, allowing us to apply the single-interval entanglement entropy formula in BCFT.

On a two-sided Cauchy slice, let $R=R_+\cup R_-$, where 
each component extends from a cut $P_\pm$ at a fixed radius 
$r_0>r_h$ to its AdS boundary. Both exterior clocks advance 
to the same future time $t$, so the Killing time is $t_K=t$ 
at $P_+$ and $t_K=-t$ at $P_-$. The coordinate choice is similar with \cite{DuSunZhang:2026}. Continuing the Euclidean 
times as $\tau_+=-it$ and $\tau_-=\beta/2+it$ gives
\begin{equation}
(w_+,\bar{w}_+)
=\left(pe^{\kappa t},pe^{-\kappa t}\right),
\qquad
(w_-,\bar{w}_-)
=\left(-pe^{-\kappa t},-pe^{\kappa t}\right),
\end{equation}
where $p=e^{\kappa\sigma(r_0)}
=\sqrt{(r_0-r_h)/(r_0+r_h)}$. 
The disk cross ratio is therefore
\begin{equation}
\eta(t)
=\frac{(w_+-w_-)(\bar{w}_+-\bar{w}_-)}
{(1-w_+\bar{w}_-)(1-w_-\bar{w}_+)}
=\frac{(r_0^2-r_h^2)\cosh^2(\kappa t)}
{r_h^2+(r_0^2-r_h^2)\cosh^2(\kappa t)}.
\end{equation}
It increases from $\eta(0)=1-r_h^2/r_0^2$ to unity, with $1-\eta(t)\sim[4r_h^2/(r_0^2-r_h^2)]e^{-2\kappa t}$ at late times. Both exteriors remain thermal. Their joint entropy grows as the mutual information between $R_+$ 
and $R_-$ decreases.

The regulated two-sided state is pure, so $S_\phi(R)=S_\phi(R^c)$, where $R^c=[P_-,P_+]$ is the single interval through the bridge. A common proper UV 
cutoff $\epsilon$ at the two cuts gives $\epsilon_\pm^{(w)}=(1-p^2)\epsilon/(2L)$. 
The geometric factor of section~2.1 becomes
\begin{equation}
\mathcal{P}_{\mathrm{JT}}
=\frac{(w_+-w_-)(\bar{w}_+-\bar{w}_-)(1-\eta)}
{\epsilon_+^{(w)}\epsilon_-^{(w)}}
=\frac{4L^2}{\epsilon^2}\eta(t).
\end{equation}
For cuts close to the horizon, the geometric term 
$\frac{1}{6}\log P_{\mathrm{JT}}$ grows with slope 
$\kappa/3$ for $1\ll\kappa t\ll-\kappa\sigma(r_0)$ 
and saturates as $\eta\to1$.

In the fixed background calculation, only the two cuts $P\pm$ carry twist insertions. The single-interval entropy is
\begin{equation}
\begin{aligned}
S_{R;\alpha}(t)
&=\frac{1}{6}\log\left[
\frac{4L^2}{\epsilon^2}\eta(t)
\right]
-\frac{1}{2}\mathcal{D}_1'(y_\alpha)
+2C_1'+S_{\mathrm{zero}}^{(\alpha)},
\\
y_{\mathrm{D}}&=1-\eta(t),
\qquad
y_{\mathrm{N}}=\eta(t).
\end{aligned}
\end{equation}
Here $C_1'$ is the normalization constant per endpoint. With the logarithm continued from $s=0$,
\begin{equation}
-\frac{1}{2}D_1'(y)
=\pi\int_0^\infty \mathrm{d}s\,
\frac{s\,\operatorname{Im}\log F_{is}(y)}
{\sinh^2(\pi s)},
\qquad
F_a(y)={}_2F_1(a,1-a;1;y).
\end{equation}

\begin{figure}[htbp]
    \centering
    \includegraphics[width=0.95\textwidth]{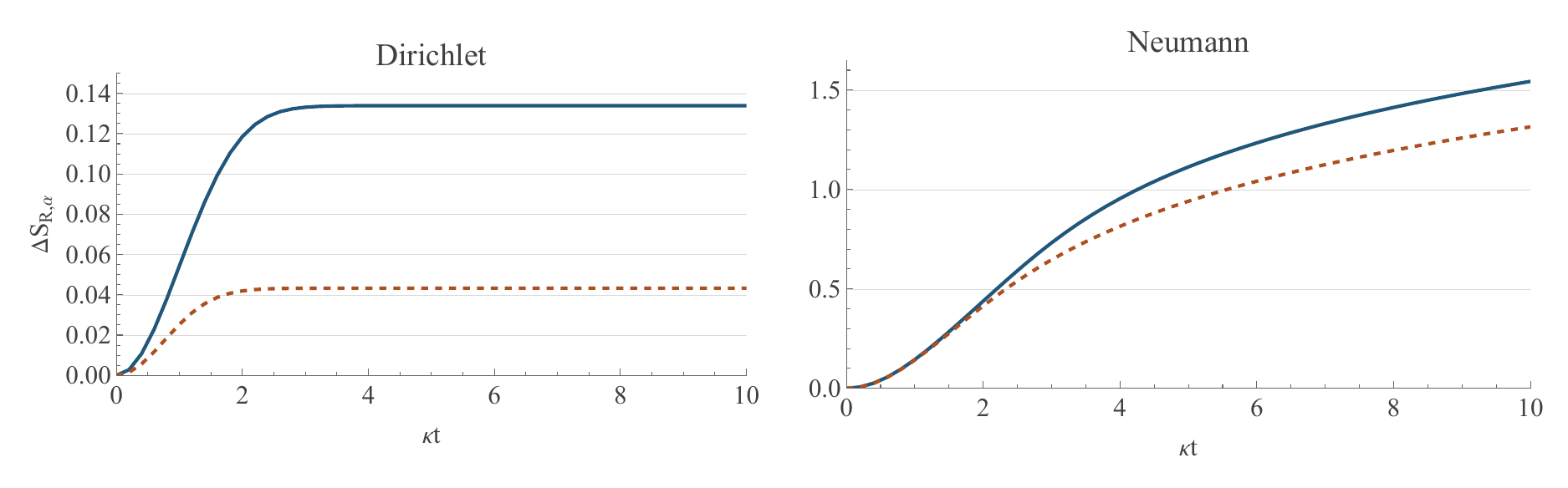}
    \caption{Entropy gains at $r_0/r_h=1.02$ (solid) and $1.10$ (dashed). The Dirichlet plateaux are $0.133879$ and $0.043276$, respectively. The Neumann zero-mode constant cancels in both gains.}
    \label{no island}
\end{figure}

With Dirichlet conditions 
$S_{\mathrm{zero}}^{(\mathrm{D})}=0$. 
Put $\delta=1-\eta$. Since $D_1'(0)=0$ and the terms linear in $\delta$ cancel, the entropy approaches its plateau from below as $e^{-4\kappa t}$,
\begin{equation}
S_{R;\mathrm{D}}(\infty)
=\frac{1}{3}\log\frac{2L}{\epsilon}+2C_1',
\qquad
S_{R;\mathrm{D}}(\infty)-S_{R;\mathrm{D}}(t)
=\frac{\delta^2}{60}+O(\delta^3).
\end{equation}
The absolute matter plateau is a constant and depends on the UV normalization. At fixed $r_0/r_h$ and dilaton, the cutoff-independent gain is $O(1)$ for one scalar, far below the two-sided horizon entropy scale 
$2S_{\mathrm{BH}}=[\Phi_0+\Phi(r_h)]/(2G_N)$ 
under semiclassical limit $S_0=\Phi_0/4G_N\gg1$ and $G_N\to0$.
Every fixed $r_0>r_h$ gives the same absolute plateau at fixed $\epsilon$. But the plotted gain 
$\Delta S_{R;\alpha}(t)=S_{R;\alpha}(t)-S_{R;\alpha}(0)$ 
retains the initial cross ratio $\eta_0=\eta(0)=1-q$,
\begin{equation}
\Delta S_{R;\mathrm{D}}(\infty;r_0)
=-\frac{1}{6}\log(1-q)+\frac{1}{2}D_1'(q),
\qquad
q=\frac{r_h^2}{r_0^2}.
\end{equation}
The gain decreases as the cuts move outward and is 
$q^2/60+O(q^3)$ for $r_0\gg r_h$. Near the horizon 
it grows as $\mathbb{u}/6-\frac{1}{2}\log \mathbb{u}+O(1)$, with $\mathbb{u}=\log(1/\eta_0)\gg1$. 
Since the location of the radiation region determines the initial value of the radiation entropy, different locations lead to different entropy increments even when the same late-time plateau is reached. This difference is illustrated in Fig.~\ref{no island}.

For NBC, the entropy gain is 
\begin{equation}
\begin{aligned}
\Delta S_{R;\mathrm{N}}(t)
&=\frac{1}{6}\log\frac{\eta(t)}{\eta_0}
-\frac{1}{2}\left[D_1'(\eta(t))-D_1'(\eta_0)\right],
\\
&=\frac{1}{2}\log\log(1/\delta)+O(1)
\\
&=\frac{1}{2}\log(\kappa t)+O(1)
\qquad (t\to\infty).\label{NBCentropy}
\end{aligned}
\end{equation}
This unbounded growth can be traced back to \eqref{FDN}. For $0<a<1$, we have $F_a(1-\delta)\sim[\sin(\pi a)/\pi]\log(1/\delta)$. 
The product of $n-1$ factors $F_{k/n}^{-1/2}$ in the replica moment then scales as $[\log(1/\delta)]^{-(n-1)/2}$, giving the double logarithm in the entropy. 
We illustrate it in Fig.~\ref{no island}.

From this result, we can see that, under DBC, no information paradox arising from a violation of the central dogma emerges. But for NBC, by contrast, the entropy grows without bound as $\log(\kappa t)$.  
The origin of this difference can be understood from the boundary operator spectrum. As conjectured in Appendix D.2.2 of Ref. \cite{Estienne2024}, NBC allow boundary vertex operators associated with fluctuations of the scalar field at the boundary. In the noncompact limit, these operators form a continuous spectrum with arbitrarily small nonzero scaling dimensions. Their collective contribution governs the late-time decay of the twist field correlation function, giving rise to the logarithmic growth of the radiation entropy. In contrast, under DBC, the scalar field is fixed at the boundary, and the leading contribution comes from the boundary identity operator rather than a continuum of low-dimensional operators. This distinction in the boundary operator spectra explains why the radiation entropy saturates under DBC but grows without bound under NBC in the strictly noncompact limit.
Moreover, the reflecting boundaries prevent information from escaping the system. Together, these features may explain why, under DBC, the radiation entropy remains consistent with the central dogma.

Does the unbounded growth of the radiation entropy under NBC genuinely violate the central dogma, thereby necessitating an island contribution? We argue that such a conclusion is not warranted within the semiclassical regime.
According to \eqref{NBCentropy}, the radiation entropy grows monotonically at late times and reaches the gravitational entropy bound when
\begin{equation}
    \frac{1}{2}\log(\kappa t_{\times})
    \simeq 2S_{\mathrm{BH}},
\end{equation}
implying an exponentially large crossover timescale $ \kappa t_{\times}\sim e^{4S_{\mathrm{BH}}}.$
Such a timescale, however, lies parametrically beyond the Heisenberg time of the black hole \cite{MertensTuriaci2023,Miyaji2025}. Indeed, the Bekenstein--Hawking entropy implies that a given microcanonical energy window contains approximately $e^{S_{\mathrm{BH}}}$ black hole microstates, with a mean level spacing of order $e^{-S_{\mathrm{BH}}}$. Resolving this spectral discreteness requires a timescale $\kappa t_{\mathrm{H}}\sim e^{S_{\mathrm{BH}}},$
at which nonperturbative quantum gravitational effects are expected to become important for sufficiently fine-grained observables.
Since $t_{\times}\gg t_{\mathrm{H}}$, the apparent violation of the central dogma arises only upon extrapolating the semiclassical result far beyond its expected regime of validity. The unbounded entropy growth under NBC should therefore not, by itself, be regarded as evidence of a breakdown of black hole unitarity or as a compelling reason to invoke the island prescription.

\subsection{Numerical check in lattice system}
\begin{figure}[htbp]
    \centering
    \includegraphics[width=1\textwidth]{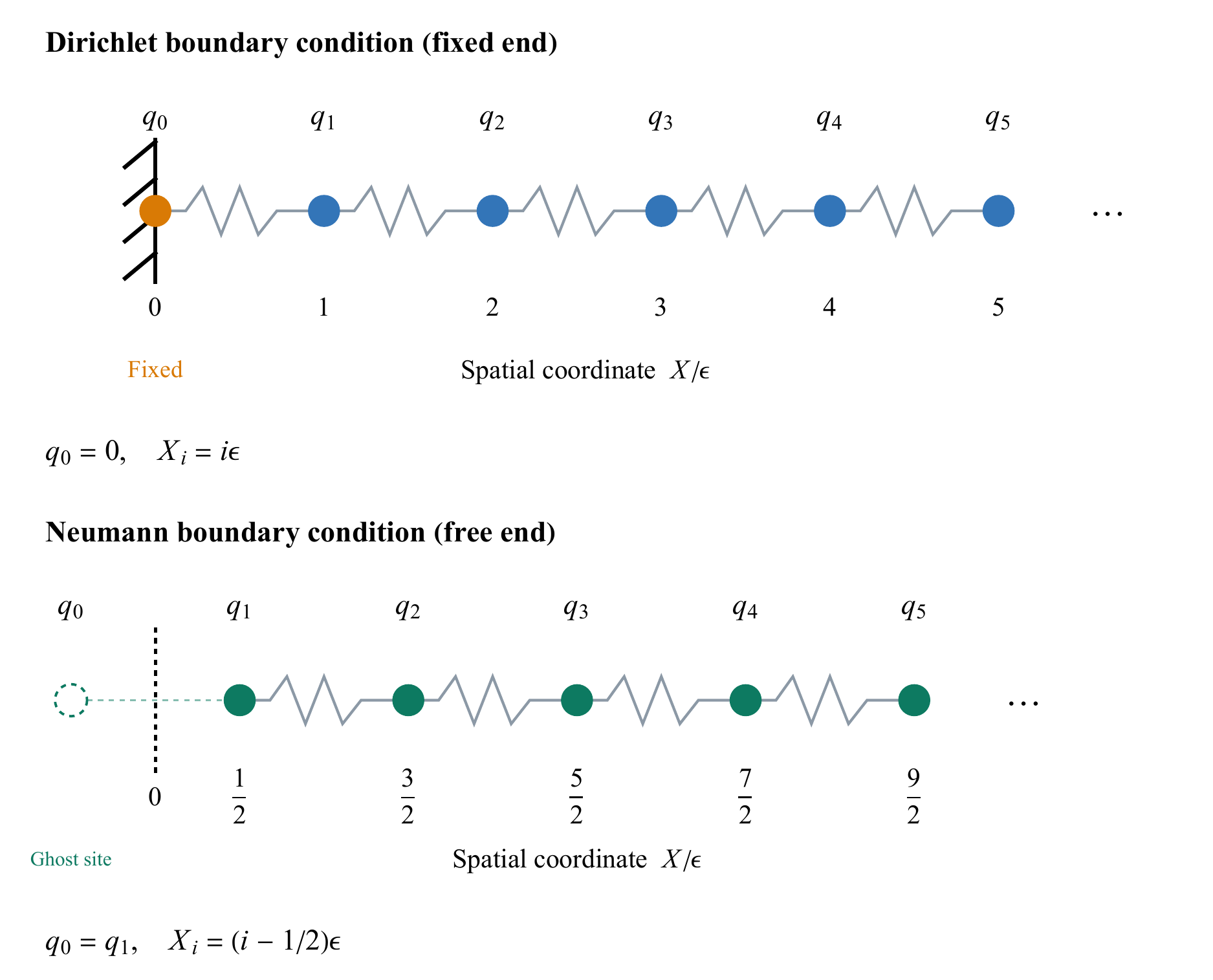}
    \caption{Implementation of Dirichlet and Neumann boundary conditions in the semi-infinite harmonic chain. The fixed site and the auxiliary mirror site are denoted by $q_0$.}
    \label{lattice}
\end{figure}

We consider a one-dimensional lattice system whose dynamics reads
\begin{equation}
H=\frac{1}{2}\sum_{i\geq 1}p_i^2
+\frac{1}{2}\sum_{i\geq 0}(q_{i+1}-q_i)^2,
\end{equation}
We plot it in Fig.~\ref{lattice}.
The DBC requires the field to vanish at the boundary, which is implemented by introducing a fixed lattice site at $X=0$.
The NBC requires the spatial derivative of the field to vanish at the boundary. On the lattice, this condition is implemented through the finite-difference approximation
\begin{equation}
    \left.\partial_X\phi\right|_{X=0}
    \simeq \frac{q_1-q_0}{\epsilon}=0.
\end{equation}
By imposing $q_0=q_1$ on the auxiliary mirror site, the boundary is naturally located midway between these two sites. Consequently, the first physical lattice site is located at $X=\epsilon/2$ \cite{Estienne2024}.
Next, we set the lattice spacing to unity, $\epsilon=1$.

\begin{figure}[htbp]
    \centering
    \includegraphics[width=0.7\textwidth]{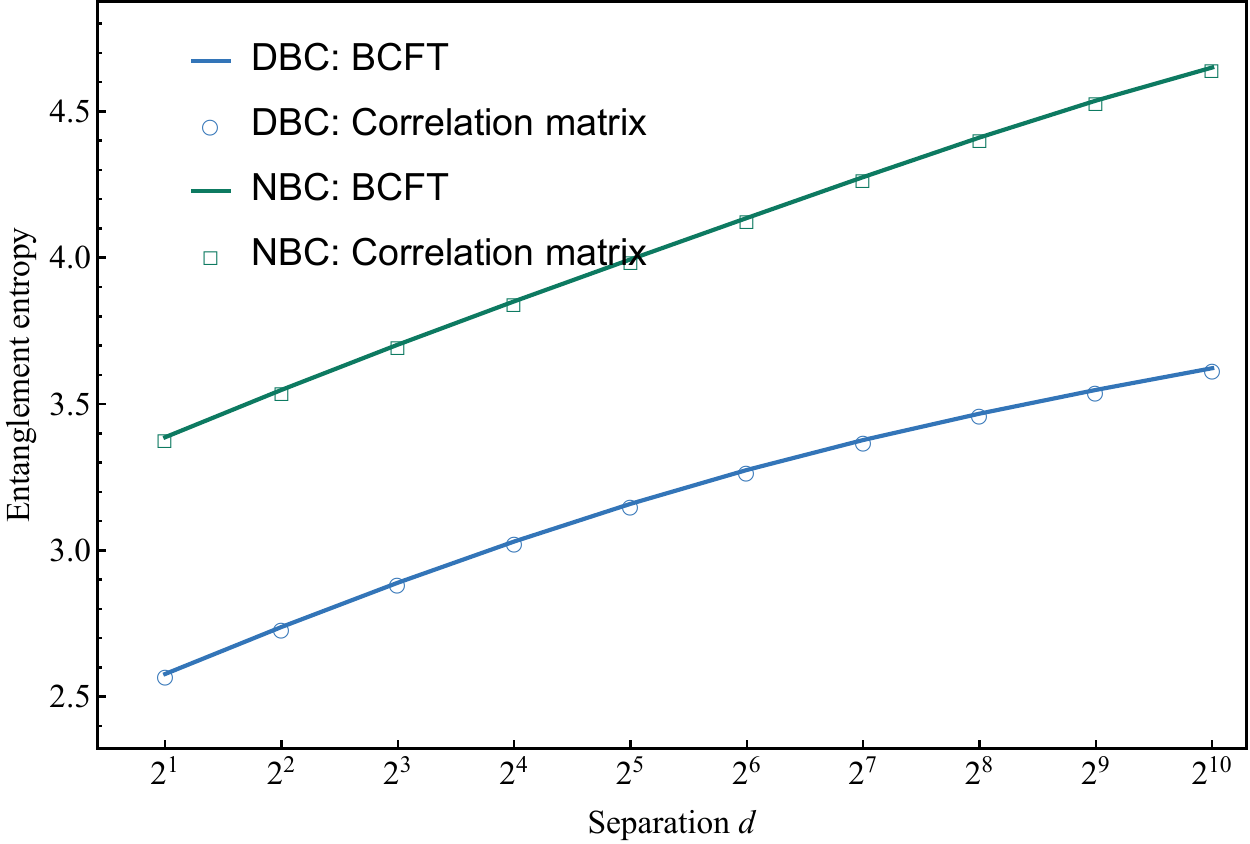}
    \caption{Comparison of the BCFT predictions and the correlation-matrix results for two intervals of 80 lattice sites each, as a function of their separation d. For Neumann boundary conditions, the common infrared divergence has been subtracted according to the prescription specified in the text.}
    \label{compare}
\end{figure}

Since each lattice site represents a spatial cell of width $\epsilon$, the endpoints of the corresponding continuum interval should be located at the edges of the spatial cells rather than at their centers. Therefore, selecting the same set of lattice sites $41,\ldots,120$ yields the corresponding continuum intervals
$        A_1^{(D)} = [40.5,120.5],$
        $A_1^{(N)} = [40,120].$
Both intervals have the same physical length of $80$. We define the subsystem as 
\begin{eqnarray}
    A^{(D)}&=&[40.5,120.5]\cup[120.5+d,200.5+d],\\
    A^{(N)}&=&[40,120]\cup[120+d,200+d],
\end{eqnarray}
where $d$ is the length between the two intervals.
We first employ the correlation matrix method \cite{Estienne2024,Peschel:2009} to numerically calculate the entanglement entropy of the lattice system.
Then, using \eqref{twointervalentropy}, we can obtain the analytical results under both NBC and DBC and compare them with the numerical results obtained using the correlation matrix method commonly employed in lattice theories, as shown in Tables~\ref{DBCtable} and \ref{NBCtable}. 
\begin{table}[htbp]
    \centering
    \begin{tabular}{cccc}
        \hline\hline
        Separation $d$ & $S_{A}^{(D)}$ 
        & Correlation matrix result & Error $\delta S_A$ \\
        \hline
        2    & 2.57753960 & 2.57778171 & $2.42\times10^{-4}$ \\
        4    & 2.73812538 & 2.73823168 & $1.06\times10^{-4}$ \\
        8    & 2.88946923 & 2.88949918 & $3.00\times10^{-5}$ \\
        16   & 3.03016649 & 3.03018086 & $1.44\times10^{-5}$ \\
        32   & 3.15894143 & 3.15895389 & $1.25\times10^{-5}$ \\
        64   & 3.27470315 & 3.27471536 & $1.22\times10^{-5}$ \\
        128  & 3.37700508 & 3.37701690 & $1.18\times10^{-5}$ \\
        256  & 3.46719387 & 3.46720531 & $1.14\times10^{-5}$ \\
        512  & 3.54824287 & 3.54825411 & $1.12\times10^{-5}$ \\
        1024 & 3.62251058 & 3.62252174 & $1.12\times10^{-5}$ \\
        \hline\hline
    \end{tabular}
    \caption{Comparison between the analytical BCFT results 
    and the numerical results obtained from the correlation 
    matrix method for the entanglement entropy of two disjoint 
    intervals under Dirichlet boundary conditions. Note $\delta S_A\equiv S_A^{\mathrm{lat}}-S_A^{\mathrm{BCFT}}$.}
    \label{DBCtable}
\end{table}
\begin{table}[htbp]
    \centering
    \begin{tabular}{cccc}
        \hline\hline
        Separation $d$ & $\widetilde{S}_{A}^{(N)}$
        & Correlation matrix result & Error $\delta S_A$ \\
        \hline
        2    & 3.38664496 & 3.38632431 & $-3.21\times10^{-4}$ \\
        4    & 3.54841221 & 3.54829850 & $-1.14\times10^{-4}$ \\
        8    & 3.70297179 & 3.70292259 & $-4.92\times10^{-5}$ \\
        16   & 3.85099476 & 3.85097294 & $-2.18\times10^{-5}$ \\
        32   & 3.99445802 & 3.99444443 & $-1.36\times10^{-5}$ \\
        64   & 4.13581322 & 4.13580150 & $-1.17\times10^{-5}$ \\
        128  & 4.27560371 & 4.27559231 & $-1.14\times10^{-5}$ \\
        256  & 4.41089069 & 4.41087937 & $-1.13\times10^{-5}$ \\
        512  & 4.53693940 & 4.53692812 & $-1.13\times10^{-5}$ \\
        1024 & 4.65019001 & 4.65017873 & $-1.13\times10^{-5}$ \\
        \hline\hline
    \end{tabular}
    \caption{Comparison between the analytical BCFT results
    and the numerical results obtained from the correlation
    matrix method for the zero-mode-subtracted entanglement
    entropy of two disjoint intervals under Neumann
    boundary conditions.}
    \label{NBCtable}
\end{table}
Note the normalization constant $C'_1$ is set to $-0.029810$.
From Tables~\ref{DBCtable} and \ref{NBCtable} and Fig.~\ref{compare}, we can see that the entanglement entropy formulas derived in this work agree well with the numerical results, with only small deviations.


\section{Conclusion}
In this work, we have studied the entanglement entropies of a noncompact free massless scalar field on the half-line with either Dirichlet or Neumann boundary conditions. Building on the single-interval calculation, we have extended the Green function method to two disjoint intervals. By combining the Fourier decomposition in replica space, the doubling trick and the Ward identities, we express the Rényi entropies in terms of determinants of period matrices. We also obtain an integral representation for the von Neumann entropy from the replica limit.

To test the two-interval results, we compare the BCFT predictions with independent correlation-matrix calculations in semi-infinite harmonic chains. After accounting for the infrared divergence associated with Neumann boundary conditions and matching the normalization conventions, we find good agreement for both types of boundary conditions over a wide range of interval separations.

As a further application, we investigate the matter entanglement entropy of two exterior regions of an eternal black hole in JT gravity with reflecting boundaries. For Dirichlet boundary conditions, the entropy approaches a finite plateau, whereas for Neumann boundary conditions, the infrared-subtracted entropy gain continues to grow logarithmically at late times in the strictly noncompact limit. This distinction is associated with the different boundary operator spectra of the two theories. The formal timescale at which the Neumann entropy gain becomes comparable to the two-sided Bekenstein–Hawking entropy is parametrically larger than the Heisenberg time of the black hole. Consequently, the fixed-background result alone does not establish a violation of the central dogma. Our analysis highlights the role of boundary conditions in determining the time dependence of matter entanglement entropy in reflecting black hole spacetimes. Having gained a preliminary understanding of black hole radiation entropy in systems with reflecting boundaries, in the future, we plan to employ half-sided modular theory to investigate evolution across the horizon and explore the algebraic structure of the black hole interior.

\newpage
\appendix
\section{Calculation of Green function of two intervals}

In this appendix, we determine the derivative Green function $G_a(z,w)$ defined on the entire complex plane. The Green function is not single-valued, as it exhibits nontrivial monodromy around the twist insertion points and has a pole as $z\to w$. These properties enable us to establish the general form of the Green function. In the following, we will determine the explicit expression for the Green function by imposing constraints on its local behavior and global monodromy.

\paragraph{Step 1: Local behavior constraints}
We fix $w$ and regard the Green function as a function of $z$. There are then three types of distinguished points: the eight twist insertion points, the coincident point $z=w$ of the two derivative operators, and the point at infinity. Away from these distinguished points, the Green function is locally holomorphic.

First, we examine the local behavior of the Green function near the twist insertion points. Let $t_i$ denote a twist insertion of either type $+$ or type $-$. Under a counterclockwise continuation around $t_i$, the derivative field $\partial_z\Phi_a$ acquires a phase $e^{-2\pi ia}$ for a $+$ insertion and $e^{2\pi ia}$ for a $-$ insertion. The conjugate Fourier field acquires the opposite phases in the variable $w$.
A local expansion term of the form $(z-t_i)^\beta$ acquires a phase $e^{2\pi i\beta}$ upon encircling $t_i$. The monodromy conditions therefore require
\begin{equation}
\beta=\begin{cases}
-a+m, & i\in +,\\
-(1-a)+m, & i\in -,\end{cases}
\qquad m\in\mathbb{Z}.
\end{equation}
These conditions determine the fractional part of the exponent but do not uniquely fix the leading singular behavior.

To further constrain the allowed exponents, we recall that the twist operator $\mathcal{O}_i$ corresponds to the lowest-weight state in the associated twisted sector, with conformal weight
\begin{equation}
h_a=\frac{a(1-a)}{2}.
\end{equation}
The OPE between the derivative field and the twist operator takes the general form
\begin{equation}
\partial\Phi_a(z)\mathcal{O}_i(t_i)
\sim
\sum_{\mathcal{X}}
C_{\mathcal{X}}
(z-t_i)^{h_{\mathcal{X}}-h_a-1}
\mathcal{X}(t_i).
\end{equation}
Since $h_{\mathcal{X}}\geq h_a$, terms with $\beta<-1$ are excluded. It is therefore convenient to introduce
\begin{equation}
\lambda_i=
\begin{cases}
a, & i\in +,\\
1-a, & i\in -,
\end{cases}
\qquad
\sum_{i=1}^{8}\lambda_i=4.
\end{equation}

Combining the monodromy conditions with the lower bound on the conformal weights, we find that the most singular allowed exponent is $-\lambda_i$. Consequently, the Green function admits the local expansion
\begin{equation}
G_a(z,w)
=
(z-t_i)^{-\lambda_i}
\sum_{m=0}^{\infty}
c_m(w)(z-t_i)^m.
\end{equation}
The corresponding local behavior in the variable $w$ follows from the replacement $a\leftrightarrow 1-a$.

When $z$ approaches a generic point $w$ away from the twist insertions, the short-distance behavior of the Green function is governed by the free field OPE
\begin{equation}
G_a(z,w)=-\frac{2}{(z-w)^2}+\mathcal{O}(1),
\qquad z\to w.
\end{equation}
Although the twist insertions may modify the regular part of the Green function, they do not affect its universal short-distance singularity.
In the Riemann-sphere description, the point at infinity is a regular point. Introducing the local coordinate $\xi=-1/z$ and noting that the derivative field has conformal weight one, we have
\begin{equation}
\partial_z\Phi_a(z)=\frac{1}{z^2}\partial_\xi\Phi_a(\xi).
\end{equation}
Since there is no operator insertion at $\xi=0$, the corresponding local correlator remains finite. Consequently, as $z\to\infty$, $G_a(z,w)=\mathcal{O}(z^{-2})$.
Similarly, as $w\to\infty$, $G_a(z,w)=\mathcal{O}(w^{-2})$.
These asymptotic conditions hold when either argument approaches infinity while the other is kept fixed at a generic finite point.

Since the local exponents at all eight branch points are known, we can factor out the corresponding branch-point singularities by introducing
\begin{equation}
f_a(z)=\prod_{i=1}^{8}(z-t_i)^{-\lambda_i},
\qquad
f_{1-a}(w)=\prod_{i=1}^{8}(w-t_i)^{-(1-\lambda_i)}.
\end{equation}
These two functions are completely determined by the local analytic properties of the Green function. We then define
\begin{equation}
\widetilde{G}_a(z,w)
=
\frac{G_a(z,w)}{f_a(z)f_{1-a}(w)}.\label{goodfunction}
\end{equation}
Since the numerator and denominator acquire identical phases upon encircling any branch point, their ratio is single-valued. Furthermore, the local expansions established above ensure that $\widetilde{G}_a(z,w)$ is regular at each branch point $t_i$. From the asymptotic behavior $f_a(z)\sim z^{-4}$, we obtain
\begin{equation}
\widetilde{G}_a(z,w)=\mathcal{O}(z^2),
\qquad z\to\infty,
\end{equation}
and similarly for the variable $w$.

Although the multivaluedness associated with the branch points has been eliminated, the pole at $z=w$ remains. Consequently, $\widetilde{G}_a(z,w)$ is meromorphic rather than holomorphic on the complex plane.
Simply subtracting the free-field double pole does not, in general, remove all the singularities of $\widetilde{G}_a(z,w)$, since the branch-point factors $f_a(z)f_{1-a}(w)$ have already been factored out. We therefore seek a particular term that reproduces the free-field OPE after restoring these factors:
\begin{equation}
G_a^{\mathrm{sing}}(z,w)
=
-2f_a(z)f_{1-a}(w)
\frac{P(z,w)}{(z-w)^2}.
\end{equation}
Requiring the correct double-pole coefficient and the absence of a simple pole is equivalent to imposing
\begin{equation}
f_a(z)f_{1-a}(w)P(z,w)
=
1+\mathcal{O}\big((z-w)^2\big).
\end{equation}

To construct $P(z,w)$, we introduce the polynomials
\begin{equation}
Q_{\pm}(z)=\prod_{i\in\pm}(z-t_i),
\qquad
Q(z)=Q_+(z)Q_-(z).
\end{equation}
The branch-point factor can then be expressed as $f_a(z)=Q_+(z)^{-a}Q_-(z)^{a-1}$. With a consistent choice of branches, we have $f_a(z)f_{1-a}(z)=1/Q(z)$. The coincidence condition therefore requires $P(w,w)=Q(w)$. Since both $Q_+(z)Q_-(w)$ and $Q_+(w)Q_-(z)$ satisfy this condition, we consider their linear combination,
\begin{equation}
P(z,w)
=
b_+Q_+(z)Q_-(w)
+
b_-Q_+(w)Q_-(z).
\end{equation}

To further eliminate the simple pole, we introduce $X=Q_+(z)Q_-(w)/[Q_+(w)Q_-(z)]$. As $z\to w$, we have $X\to 1$, and
\begin{equation}
f_a(z)f_{1-a}(w)P(z,w)
=
b_+X^{1-a}+b_-X^{-a}.
\end{equation}
Requiring this expression to equal unity and its first derivative with respect to $X$ to vanish at $X=1$ yields $b_++b_-=1$ and $(1-a)b_+-ab_-=0$. Solving these two equations, we obtain
\begin{equation}
P(z,w)
=
aQ_+(z)Q_-(w)
+
(1-a)Q_+(w)Q_-(z).
\end{equation}
This polynomial constitutes a convenient particular solution satisfying the local OPE constraints and introduces no additional physical degrees of freedom.

We now define the remaining function as $-2A_a(z,w)=\widetilde{G}_a(z,w)+2P(z,w)/(z-w)^2$. By construction, $A_a(z,w)$ is single-valued and free of singularities throughout the finite complex plane, with asymptotic growth bounded by $\mathcal{O}(z^2)$ and $\mathcal{O}(w^2)$ in the respective variables. According to the generalized Liouville theorem \cite{Stein:2003complex}, an entire function with at most quadratic growth must be a polynomial of degree no greater than two. This follows directly from the Cauchy estimates: if the maximum modulus on a circle of radius $R$ grows as $\mathcal{O}(R^2)$, all Taylor coefficients of order three and higher must vanish as $R\to\infty$.
Applying this theorem separately to both variables, we obtain the general form of the Green function:
\begin{equation}
G_a(z,w)=-2f_a(z)f_{1-a}(w)
\left[\frac{P(z,w)}{(z-w)^2}+A_a(z,w)\right],
\qquad
A_a(z,w)=\sum_{p,l=0}^{2}A_{pl}z^pw^l.\label{Azw}
\end{equation}
The coefficients $A_{pl}$ depend on the eight branch points and the Fourier mode parameter $a$, but are independent of $z$ and $w$. Adding any polynomial of the above form preserves the prescribed monodromy, the allowed local singularities at the branch points, the coincident-point singularity, and the asymptotic behavior at infinity. Consequently, the nine undetermined coefficients represent the remaining global degrees of freedom that cannot be fixed by local analytic constraints alone. Their determination requires additional global monodromy conditions.

For our purposes, the full Green function at arbitrary points is not required; only its finite part in the coincident-point limit is needed. Substituting Eq.~\eqref{Azw} into the point-splitting formula, we obtain
\begin{equation}
\langle T(z)\rangle_a
=
\lim_{w\to z}
\frac{f_a(z)f_{1-a}(w)P(z,w)-1}{(z-w)^2}
+
\frac{A_a(z,z)}{Q(z)}.
\end{equation}
Introducing $\Theta_\pm(z)=Q_\pm'(z)/Q_\pm(z)
=\sum_{i\in\pm}(z-t_i)^{-1}$ and $\vartheta=\log X$, and using the particular solution for $P(z,w)$ obtained above, we find
\begin{equation}
\begin{aligned}
aX^{1-a}+(1-a)X^{-a}
&=1+\frac{1}{2}a(1-a)\vartheta^2
+\mathcal{O}(\vartheta^3),\\
\vartheta
&=-\left(\Theta_+-\Theta_-\right)(w-z)
+\mathcal{O}\big((w-z)^2\big).
\end{aligned}
\end{equation}
The absence of the linear term is consistent with the requirement that the Green function contains no simple pole at $z=w$. Consequently, the stress-tensor expectation value takes the form
\begin{equation}
\langle T(z)\rangle_a
=
h_a\left[\Theta_+(z)-\Theta_-(z)\right]^2
+\frac{A_a(z,z)}{Q(z)},
\qquad
h_a=\frac{1}{2}a(1-a).
\end{equation}
The first term is completely determined by the local analytic constraints, while the second contains the remaining undetermined contribution. Near each branch point $t_i$, the coefficient of the double pole in the first term is precisely the conformal weight $h_a$ of the twist operator. At infinity, since there are four branch points of each type, we have $\Theta_+(z)-\Theta_-(z)=\mathcal{O}(z^{-2})$. Both terms therefore decay as $\mathcal{O}(z^{-4})$, consistently with the conformal weight two of the stress tensor.

Near each branch point $t_i$, we write $\Theta_+(z)-\Theta_-(z)={s}_i/(z-t_i)+\Omega_i(z)$, where ${s}_i=\pm 1$ denotes the type of the twist insertion and $\Omega_i(z)$ is regular at $z=t_i$. Upon squaring this expression, the simple pole arises from the cross term $2s_i\Omega_i(t_i)/(z-t_i)$. We therefore obtain
\begin{equation}
\underset{z=t_i}{\operatorname{Res}}
\,h_a(\Theta_+-\Theta_-)^2=a(1-a)
\left[\sum_{\substack{j\neq i\\s_j=s_i}}\frac{1}{t_i-t_j}
-\sum_{\substack{j\\s_j\neq s_i}}\frac{1}{t_i-t_j}\right].\label{Theta}
\end{equation}
Since $Q(z)$ has a simple zero at $z=t_i$, the residue of the remaining undetermined term is given by
\begin{equation}
\underset{z=t_i}{\operatorname{Res}}
\frac{A_a(z,z)}{Q(z)}
=
\frac{A_a(t_i,t_i)}{Q'(t_i)}.\label{ResAQ}
\end{equation}
Thus, rather than determining the full Green function, our remaining task is to impose the global constraints on $A_a(z,w)$ and extract the quantities required in Eq.~\eqref{ResAQ}.

\qquad
\qquad

\paragraph{Step 2: Global monodromy constraints}
To determine the residue function $A_a(z,w)$, we need to find another constraints. The global single-valuedness of the original noncompact scalar field on the replica Riemann surface provides a natural starting point.
To formulate these constraints explicitly, we return to the $n$-sheeted replica surface, where the topology of the closed cycles and their associated contour integrals can be properly identified. On the n-sheeted surface, we impose
\begin{equation}
\oint_{\mathcal{L}}\mathrm{d}\phi=0.
\end{equation}
Dirichlet boundary conditions further require the scalar field to take the same fixed value, chosen to be zero, on the boundary of each replica sheet. Consequently, even if the endpoints of a path $\mathcal{L}$ lie on distinct boundary components, the field difference between them vanishes, provided that both endpoints lie on the boundary
\begin{equation}
\int_{\mathcal{L}}\mathrm{d}\phi=0.
\end{equation}
In contrast, Neumann boundary conditions fix the normal derivative rather than the boundary value of the scalar field. Therefore, no additional constraint on such relative paths is imposed in the Neumann case.
These conditions hold for the original scalar field on the replica surface and, by linearity of the Fourier transformation, also apply to each Fourier sector. The differential of the original scalar field is given by $\mathrm{d}\Phi=\partial\Phi\,\mathrm{d}\zeta+\bar{\partial}\Phi\,\mathrm{d}\bar{\zeta}$, whereas the Green function on the doubled surface involves only holomorphic derivatives. The doubling trick allows us to express both contributions in terms of the analytically continued holomorphic derivative.

Let $\sigma(\zeta)=-\bar{\zeta}$ denote the reflection across the imaginary axis. On the boundary, the vanishing tangential derivative for DBC implies $\partial\Phi=\bar{\partial}\Phi$, while the vanishing normal derivative for NBC implies $\partial\Phi=-\bar{\partial}\Phi$. By analytically continuing the holomorphic derivative to the reflected half-plane through these boundary conditions, we obtain
\begin{equation}
\bar{\partial}\Phi(\zeta)
=
\pm\partial\Phi(\sigma(\zeta)),
\qquad
\int_{\mathcal{L}}\mathrm{d}\Phi
=
\int_{\mathcal{L}\mp\sigma(\mathcal{L})}
\partial\Phi(z)\,\mathrm{d}z,
\end{equation}
where the upper and lower signs correspond to DBC and NBC, respectively, and we have used $\mathrm{d}z=-\mathrm{d}\bar{\zeta}$ in the reflected half-plane.

The original single-valuedness conditions on the physical replica surface can thus be reformulated as period constraints on the doubled surface. The corresponding integration cycles are constructed by subtracting the reflected paths for DBC and adding them for NBC.
Inserting these constraints into the correlation function defining the Green function, with $w$ fixed away from the integration contour, we obtain
\begin{equation}
\oint_{\Gamma}G_a(z,w)\,\mathrm{d}z=0,\label{contourzero}
\end{equation}
where $\Gamma$ denotes the corresponding closed cycle on the doubled replica surface.

\begin{figure}[htbp]
    \centering
    \includegraphics[width=1\textwidth]{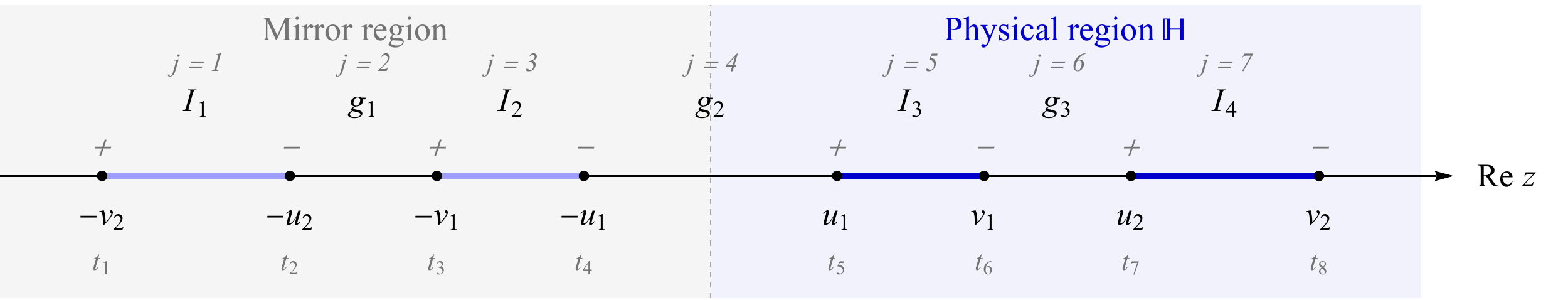}
    \caption{The eight insertion points and the seven segments
    along the real axis. The physical branch cuts
    $I_3=A_1$ and $I_4=A_2$ are shown in dark blue,
    while their mirror images $I_1$ and $I_2$ are shown
    in light blue. The gaps are denoted by $g_1$, $g_2$,
    and $g_3$, and the segment indices $j$ are indicated
    in the upper row. The symbols $+$ and $-$ correspond
    to twist fields $\mathcal{T}_a$ with exponent $a$
    and anti-twist fields $\mathcal{T}_a^\dagger$ with
    exponent $1-a$, respectively. The dashed line represents
    the original boundary along the imaginary axis.}
    \label{f}
\end{figure}

To explicitly evaluate the above contour integrals, we first need to address how the function $f_a$, which is multivalued on a single sheet, becomes single-valued on the multi-sheeted Riemann surface, thereby allowing the contour integration of $G_a$ to be carried out consistently. A definite choice of branches is required. Taking the principal branch of each factor $(z-t_i)^{-\lambda_i}$ in $f_a(z)$, the boundary values on the two sides of the real axis satisfy
\begin{equation}
f_a(x-i0)
=
e^{2\pi i\sum_{t_h>x}\lambda_h}
f_a(x+i0).
\end{equation}
Since the $+$ and $-$ branch points alternate along the real axis and the exponents associated with adjacent points sum to unity, nontrivial discontinuities occur only across the four intervals $I_m$. We define
\begin{equation}
I_m=(t_{2m-1},t_{2m}),
\qquad m=1,\ldots,4,
\end{equation}
and the three intervening gaps as
\begin{equation}
g_m=(t_{2m},t_{2m+1}),
\qquad m=1,2,3.
\end{equation}
We illustrate them in Fig.~\ref{f}.
Across each branch cut $I_m$, the ratio of the lower to the upper boundary value is $e^{-2\pi ia}$, whereas no discontinuity occurs across the gaps $g_m$.
We find that the contour integrals along noncontractible cycles on the doubled $n$-sheeted Riemann surface can be expressed in terms of the elementary cycles associated with the seven intervals on the real axis and their counterparts on different replica sheets. Each elementary cycle starts from the left endpoint of an interval, proceeds along the real axis to its right endpoint, passes through the branch point onto an adjacent replica sheet, and then returns to the initial branch point along the same interval in the opposite direction. For a given Fourier mode, we denote the seven representative cycles associated with these intervals by $\delta_j$, with $j=1,2,\ldots,7$.
For a single-valued function $\psi(z)$ that is regular along the integration path, we have
\begin{equation}
\oint_{\delta_j}\psi(z)f_a(z)\,\mathrm{d}z=(1-e^{-2\pi ia})
\int_{t_j}^{t_{j+1}}
\psi(x)f_a(x+i0)\,\mathrm{d}x.\label{psi}
\end{equation}
The period integrals on the multi-sheeted Riemann surface can thus be reduced to ordinary integrals along the real axis.

For a branch-cut interval, the cycle $\delta_j$ is equivalent to a clockwise contour enclosing the corresponding branch cut. Since a large contour enclosing all four branch cuts can be contracted through infinity, the elementary cycles satisfy the following homological relation:
\begin{equation}
\delta_1+\delta_3+\delta_5+\delta_7=0.
\end{equation}
Furthermore, with a compatible choice of the reflection on the replica sheets, the mirror symmetry implies
\begin{equation}
\sigma(\delta_j)=-\delta_{8-j}.
\end{equation}
The latter relation follows from the fact that the mirror reflection maps the $j$-th interval to the $(8-j)$-th interval while reversing its orientation. Consequently, the seven elementary cycles are not all independent.

The paths labeled by $\delta_j$ constitute the mathematically admissible elementary cycles on the doubled replica surface. However, when imposing the constraints in Eq.~\eqref{contourzero}, we only require the vanishing of the integrals along those cycles induced by the physical paths on the original replica surface with boundaries, prior to the doubling procedure. There are essentially four types of such paths:

(a) Consider a closed path encircling $A_1$ on a single replica sheet. The corresponding cycle is $\mathcal{L}=-\delta_5$, with its mirror image given by $\sigma(\mathcal{L})=\delta_3$. Taking the difference for DBC and the sum for NBC yields $\delta_3+\delta_5$ and $\delta_3-\delta_5$, respectively, up to an overall sign that does not affect the vanishing-period condition.

(b) Consider a path that crosses $A_1$ onto the next replica sheet and returns through $A_2$. This path can be continuously deformed into a cycle associated with the gap between the two branch cuts, namely $\mathcal{L}=\delta_6$, with its mirror image given by $\sigma(\mathcal{L})=-\delta_2$. The corresponding cycles are therefore $\delta_2+\delta_6$ for DBC and $\delta_2-\delta_6$ for NBC.

(c) Consider a path starting from the boundary of one replica sheet, passing around $u_1$, and ending at the boundary of the adjacent sheet. Although this path is not closed on the physical replica surface, DBC fixes the field values at both endpoints, requiring the field difference to vanish. Subtracting its mirror image yields a closed cycle on the doubled surface, precisely $\delta_4$. No analogous constraint arises for NBC.

(d) Consider a closed path encircling both physical branch cuts on a single replica sheet. In this case, $\mathcal{L}=-(\delta_5+\delta_7)$, and its mirror image is $\sigma(\mathcal{L})=\delta_1+\delta_3=\mathcal{L}$. The difference therefore vanishes identically for DBC, whereas the sum yields the constraint associated with $\delta_5+\delta_7$ for NBC.

Collecting these results, we obtain three independent representative cycles for each boundary condition:
\begin{equation}
\begin{aligned}
\mathrm{DBC}:\quad
(\Gamma_1,\Gamma_2,\Gamma_3)
&=(\delta_3+\delta_5,\,
\delta_2+\delta_6,\,
\delta_4),\\
\mathrm{NBC}:\quad
(\Gamma_1,\Gamma_2,\Gamma_3)
&=(\delta_3-\delta_5,\,
\delta_2-\delta_6,\,
\delta_5+\delta_7).
\end{aligned}
\end{equation}

\begin{figure}
    \centering
    \includegraphics[width=0.8\linewidth]{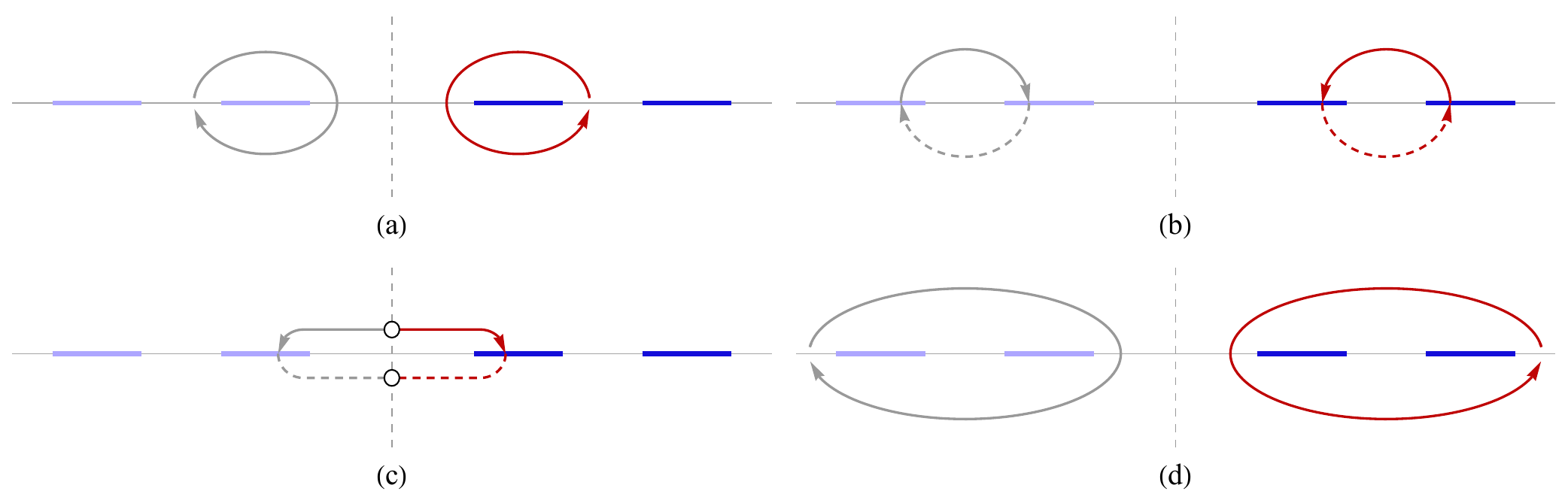}
    \caption{The four classes of physical paths and their mirror images on the doubled replica surface. Red and gray curves denote
the physical paths and their mirror images, respectively.
Dashed curves represent path segments on adjacent replica
sheets. The paths are shown schematically and may be
continuously deformed without crossing singularities.}
    \label{4 paths}
\end{figure}

We plot them in Fig.~\ref{4 paths}.
Substituting the Green function obtained above into the period constraints and removing the common factors independent of $z$, we obtain
\begin{equation}
\oint_{\Gamma_r}f_a(z)
\left[\frac{P(z,w)}{(z-w)^2}+A_a(z,w)
\right]\mathrm{d}z=0,
\qquad r=1,2,3.\label{periodconstraints}
\end{equation}
Writing $A_a(z,w)=\sum_{p=0}^{2}z^p A_p(w)$, where $A_p(w)=\sum_{l=0}^{2}A_{pl}w^l$, we see that for fixed $w$, there are only three unknown quantities, namely $A_0(w)$, $A_1(w)$, and $A_2(w)$. 
For fixed $w$, we rewrite the unknown polynomial as
\begin{equation}
A_a(z,w)=A_0(w)+zA_1(w)+z^2A_2(w).
\end{equation}
Substituting this expression into the period constraints \eqref{periodconstraints}
we obtain a system of three linear equations:
\begin{equation}
\begin{aligned}
W_{10}A_0(w)+W_{11}A_1(w)+W_{12}A_2(w)&=-J_1(w),\\
W_{20}A_0(w)+W_{21}A_1(w)+W_{22}A_2(w)&=-J_2(w),\\
W_{30}A_0(w)+W_{31}A_1(w)+W_{32}A_2(w)&=-J_3(w).
\end{aligned}
\end{equation}
Here, omitting the normalization factors for the moment, we define the period matrix elements as
\begin{equation}
W_{rp}=\oint_{\Gamma_r}z^pf_a(z)\,\mathrm{d}z,
\end{equation}
and the inhomogeneous terms as
\begin{equation}
J_r(w)=\oint_{\Gamma_r}
\frac{f_a(z)P(z,w)}{(z-w)^2}\,\mathrm{d}z,\label{defineJ}
\end{equation}
where $r=1,2,3$ and $p=0,1,2$.
Provided that the period matrix $W$ is invertible, this system of three linear equations uniquely determines $A_a(z,w)$.
The linearity of integration naturally motivates the introduction of three basis differentials,
\begin{equation}
\omega_p=z^pf_a(z)\,\mathrm{d}z,
\qquad p=0,1,2.
\end{equation}
These differentials possess an important geometric property: they are holomorphic on the doubled replica surface. Although $f_a(z)$ is singular at the branch points on the complex plane, the appropriate local coordinate on the replica surface is defined by $z-t_i=\xi^n$. In this coordinate, the potentially singular factor in $\omega_p$ becomes $\xi^{n-1-n\lambda_i}\mathrm{d}\xi$, where the exponent is a nonnegative integer. Hence, $\omega_p$ is regular at each branch point.
At infinity, introducing the local coordinate $\tilde{z}=1/z$, we have $\omega_p\sim-\tilde{z}^{2-p}\mathrm{d}\tilde{z}$, which is also regular for $p=0,1,2$. Any additional differential with $p\geq 3$ would develop a pole at infinity. Therefore, these three differentials form a basis of holomorphic differentials in the corresponding Fourier sector. Their holomorphicity further ensures that the associated period integrals depend only on the homology classes of the integration cycles.

\paragraph{Step 3:  Residues of the stress-tensor expectation value}
On the upper side of the $j$-th interval along the real axis, each branch point to the right of $x$ contributes a phase factor $e^{-i\pi\lambda_h}$. Hence,
\begin{equation}
f_a(x+i0)=e^{-i\pi\sum_{h>j}\lambda_h}
\prod_{i=1}^{8}|x-t_i|^{-\lambda_i},
\qquad t_j<x<t_{j+1}.
\end{equation}
The phase factors associated with the seven consecutive intervals are $e^{i\pi a}$, $-1$, $-e^{i\pi a}$, $1$, $e^{i\pi a}$, $-1$, and $-e^{i\pi a}$, respectively. This motivates the introduction of the following row vectors, with components labeled by $p=0,1,2$:
\begin{equation}
\begin{aligned}
(K_m)_p
&=\int_{I_m}
x^p\prod_{i=1}^{8}|x-t_i|^{-\lambda_i}\,\mathrm{d}x,
\qquad m=1,\ldots,4,\\
(L_m)_p
&=\int_{g_m}
x^p\prod_{i=1}^{8}|x-t_i|^{-\lambda_i}\,\mathrm{d}x,
\qquad m=1,2,3.\label{KM}
\end{aligned}
\end{equation}
Each vector consists of three components, corresponding to integrals of the same weight function multiplied by $1$, $x$, and $x^2$, respectively. Since the exponents at the integration endpoints lie between $-1$ and $0$, these integrals are convergent.

Using Eq.~\eqref{psi} together with the identity $1-e^{-2\pi ia}=2i\sin(\pi a)e^{-i\pi a}$, the periods along the seven elementary cycles are obtained as
\begin{equation}
\begin{aligned}
\left(
\oint_{\delta_j}\omega_p
\right)_{j=1}^{7}
=2i\sin(\pi a)
\big(
&K_1,-e^{-i\pi a}L_1,-K_2,
e^{-i\pi a}L_2,\\
&K_3,-e^{-i\pi a}L_3,-K_4
\big)_p.
\end{aligned}
\end{equation}
Furthermore, the homological relation among the four cycles enclosing the branch cuts implies $K_1-K_2+K_3-K_4=0$.

Multiplying each of the three period equations by a nonzero factor $\nu_r$ leaves the solution unchanged. To eliminate the complex phase factors, we adopt the following normalization:
\begin{equation}
\begin{aligned}
(\nu_r^{(\mathrm{D})})_{r=1}^{3}
&=
\frac{1}{2\pi i}
\left(-1,-e^{i\pi a},e^{i\pi a}\right),\\
(\nu_r^{(\mathrm{N})})_{r=1}^{3}
&=
\frac{1}{2\pi i}
\left(-1,-e^{i\pi a},-1\right).
\end{aligned}
\end{equation}
The normalized period matrix is therefore defined as
\begin{equation}
W_{rp}^{(\alpha)}(a)
=
\nu_r^{(\alpha)}
\oint_{\Gamma_r^{(\alpha)}}\omega_p,
\qquad \alpha=\mathrm{D},\mathrm{N}.
\end{equation}
Substituting the explicit expressions for the elementary periods and the corresponding integration cycles, we obtain
\begin{equation}
W^{(\mathrm{D})}(a)
=
\frac{\sin(\pi a)}{\pi}
\begin{pmatrix}
K_2-K_3\\
L_1+L_3\\
L_2 \label{period}
\end{pmatrix},
\end{equation}
and
\begin{equation}
W^{(\mathrm{N})}(a)
=
\frac{\sin(\pi a)}{\pi}
\begin{pmatrix}
K_2+K_3\\
L_1-L_3\\
K_4-K_3
\end{pmatrix}.
\end{equation}
Each row of these matrices is a three-component vector, while each column corresponds to a basis differential labeled by $p=0,1,2$. The period matrix is thus precisely the coefficient matrix of the system of three linear equations arising from the global constraints. For real $a$, both period matrices are real.

We next turn to the evaluation of $J_r(w)$ using the definition in Eq.~\eqref{defineJ}. The expression for $J_r(w)$ still contains the factor $(z-w)^{-2}$, and we need to establish its consistency with the quadratic polynomial form of $A_p(w)$ derived above. To this end, we decompose the integrand into a total derivative, whose period integral vanishes, and a regular contribution. We introduce the Taylor remainder
\begin{equation}
\begin{aligned}
R_\pm(w,z)
&=
\frac{Q_\pm(w)-Q_\pm(z)-(w-z)Q_\pm'(z)}
{(w-z)^2}\\
&=
\frac{Q_\pm''(z)}{2}
+\frac{Q_\pm'''(z)}{6}(w-z)
+\frac{Q_\pm''''(z)}{24}(w-z)^2.
\end{aligned}
\end{equation}
Since $Q_\pm$ are quartic polynomials, $R_\pm(w,z)$ are exactly quadratic polynomials in $w$, with no higher-order terms omitted. Substituting the expansion $Q_\pm(w)=Q_\pm(z)+(w-z)Q_\pm'(z)+(w-z)^2R_\pm(w,z)$ into $P(z,w)$ and using the identity
\begin{equation}
(Qf_a)'
=
f_a\left[(1-a)Q_+'Q_-+aQ_+Q_-'\right],
\end{equation}
we obtain
\begin{equation}
\begin{aligned}
\frac{f_a(z)P(z,w)}{(z-w)^2}
={}&
\partial_z\left[
\frac{Q(z)f_a(z)}{w-z}
\right]\\
&+f_a(z)\left[
aQ_+(z)R_-(w,z)
+(1-a)Q_-(z)R_+(w,z)
\right].
\end{aligned}
\end{equation}
The primitive appearing in the total derivative is single-valued on the doubled replica surface. Its integral along any closed cycle avoiding the poles therefore vanishes. Consequently, the normalized inhomogeneous term reduces to
\begin{equation}
J_r(w)=\nu_r\oint_{\Gamma_r}
f_a(z)
\left[aQ_+(z)R_-(w,z)+(1-a)Q_-(z)R_+(w,z)\right]\mathrm{d}z.\label{Jvector}
\end{equation}
This expression explicitly establishes that $J_r(w)$ is a polynomial of degree at most two in $w$. Moreover, the absence of a simple pole at $z=w$ ensures that deforming the integration contour across $w$ introduces no additional residue.

Let $\mathbf{v}(z)=(1,z,z^2)^T$ and $\mathbf{A}(w)=(A_0(w),A_1(w),A_2(w))^T$. The period constraints can be written in matrix form as
\begin{equation}
W\mathbf{A}(w)=-\mathbf{J}(w).
\end{equation}
For the replica values $a=k/n$, with $k=1,\ldots,n-1$, the period matrix $W$ is invertible. This follows from the geometric properties of the integration cycles rather than merely from the equality between the number of equations and unknowns.

Suppose that $W\mathbf{b}=0$. Then the holomorphic differential $\omega=\sum_p b_p\omega_p$ has vanishing periods along the three representative cycles. Since cyclic permutations of the replica sheets introduce only phase factors, its periods also vanish along all corresponding cycles of the prescribed mirror parity.
The mirror reflection is orientation-reversing, and hence the intersection number between any two cycles of the same mirror parity vanishes. The corresponding eigenspace has dimension equal to the genus and therefore constitutes a Lagrangian subspace of the first homology group. We choose a symplectic basis $(\gamma_s,\tilde{\gamma}_s)$ such that the cycles $\gamma_s$ span this subspace. With a compatible intersection convention, the Riemann bilinear relations yield
\begin{equation}
\begin{aligned}
&\frac{i}{2}\int_{D(\mathbb{H}_n)}
\omega\wedge\bar{\omega}\\
&=\frac{i}{2}\sum_{s=1}^{3(n-1)}
\left(\oint_{\gamma_s}\omega
\oint_{\tilde{\gamma}_s}\bar{\omega}
-\oint_{\tilde{\gamma}_s}\omega
\oint_{\gamma_s}\bar{\omega}\right)=0.
\end{aligned}
\end{equation}
Since the left-hand side defines a nonnegative norm that vanishes only when $\omega=0$, we conclude that $\omega=0$ and hence $\mathbf{b}=0$. This establishes the invertibility of $W$.

Consequently, the remaining polynomial is uniquely determined as
\begin{equation}
A_a(z,w)=-\mathbf{v}(z)^T W^{-1}\mathbf{J}(w).\label{A=vWJ}
\end{equation}
This determines all nine unknown coefficients and hence the Green function itself. However, we do not need to evaluate these coefficients individually, since the Ward identities require only the diagonal values $A_a(t_i,t_i)$ at the eight branch points.

As shown above, the only undetermined contribution to the residue is $A_a(t_i,t_i)/Q'(t_i)$. We therefore evaluate Eq.~\eqref{A=vWJ} directly at $w=t_i$. First, consider a branch point of type $+$, for which $Q_+(t_i)=0$ and $P(z,t_i)=aQ_+(z)Q_-(t_i)$. Introducing $Q_{+,i}(z)=Q_+(z)/(z-t_i)$, we have $Q'(t_i)=Q_{+,i}(t_i)Q_-(t_i)$, and hence
\begin{equation}
\begin{aligned}
\frac{P(z,t_i)}{(z-t_i)^2Q'(t_i)}
&=
\lambda_i
\left[
\frac{1}{z-t_i}+\varpi_i(z)
\right],\\
\varpi_i(z)
&=
\frac{Q_{+,i}(z)/Q_{+,i}(t_i)-1}{z-t_i}.\label{A38}
\end{aligned}
\end{equation}
The corresponding expression for a branch point of type $-$ follows from the replacements $Q_+\leftrightarrow Q_-$ and $a\leftrightarrow 1-a$. Since the numerator of $\varpi_i(z)$ vanishes at $z=t_i$, $\varpi_i(z)$ is a polynomial of degree at most two and can therefore be written as $\varpi_i(z)=\mathbf{v}(z)^T\mathbf{p}_i$. In particular, its value at $z=t_i$ is given by
\begin{equation}
\varpi_i(t_i)
=
\sum_{\substack{j\neq i\\s_j=s_i}}
\frac{1}{t_i-t_j}.
\end{equation}
This decomposition separates the inhomogeneous period integral into two contributions: one involving the factor $(z-t_i)^{-1}$ and the other involving a polynomial that lies precisely in the basis used to construct the period matrix $W$.
We define a three-component column vector $\mathbf{c}_i$ with components
\begin{equation}
(\mathbf{c}_i)_r
=
\nu_r\oint_{\Gamma_r}
\frac{f_a(z)}{z-t_i}\,\mathrm{d}z.
\end{equation}
Unlike the period integrals defining $W$, these integrals cannot be directly reduced to convergent real-axis integrals through the branch point $t_i$. Instead, they must be evaluated along closed contour representatives avoiding this branch point. In the local coordinate $z-t_i=\xi^n$, the differential takes the form of $\xi^{-n\lambda_i-1}\mathrm{d}\xi$ multiplied by a power series in $\xi^n$. Since there is no $\xi^{-1}\mathrm{d}\xi$ term, the differential has vanishing residue at $t_i$, and its periods are well defined.

Combining Eqs.~\eqref{A38} and \eqref{Jvector}, we obtain
\begin{equation}
\frac{\mathbf{J}(t_i)}{Q'(t_i)}
=
\lambda_i
\left(
\mathbf{c}_i+W\mathbf{p}_i
\right).
\end{equation}
Substituting this expression into Eq.~\eqref{A=vWJ} and using $W^{-1}W\mathbf{p}_i=\mathbf{p}_i$, we arrive at
\begin{equation}
\frac{A_a(t_i,t_i)}{Q'(t_i)}=-\lambda_i\mathbf{v}(t_i)^TW^{-1}\mathbf{c}_i
-\lambda_i\sum_{\substack{j\neq i\\s_j=s_i}}
\frac{1}{t_i-t_j}.\label{A/Q}
\end{equation}

We note that $\partial_{t_i}f_a(z)=\lambda_i f_a(z)/(z-t_i)$, which precisely reproduces the integrand appearing in $\mathbf{c}_i$. By continuously deforming the integration cycles as the branch points vary and choosing contour representatives that avoid the branch points, we may differentiate under the integral sign. Here, the derivatives with respect to the individual branch points $t_i$ are understood in an auxiliary configuration in which the eight branch points are treated as independent variables. The mirror symmetry of the physical configuration is subsequently restored through the chain rule in Eq.~\eqref{chain}.

Using the polynomial division identity
\begin{equation}
\frac{z^p}{z-t_i}
=
\frac{t_i^p}{z-t_i}
+
\sum_{q=0}^{p-1}t_i^{p-1-q}z^q,
\end{equation}
we obtain
\begin{equation}
\partial_{t_i}W
=
\lambda_i
\left[
\mathbf{c}_i\mathbf{v}(t_i)^T+WU_i
\right],
\qquad
(U_i)_{qp}
=
\begin{cases}
t_i^{p-1-q}, & q<p,\\
0, & q\geq p.
\end{cases}
\end{equation}
Since $U_i$ is strictly upper triangular, its trace vanishes. Jacobi's formula for the derivative of a determinant then yields
\begin{equation}
\begin{aligned}
\partial_{t_i}\log|\det W|
&=\operatorname{tr}
\left(W^{-1}\partial_{t_i}W\right)\\
&=\lambda_i\mathbf{v}(t_i)^T
W^{-1}\mathbf{c}_i.
\end{aligned}
\end{equation}
The determinant of the period matrix thus arises naturally from the fact that differentiating $W$ with respect to the branch points generates precisely the period integrals required in the evaluation of the residues.

Substituting this result into Eq.~\eqref{A/Q} and combining it with the known contribution in Eq.~\eqref{Theta}, we find that the coefficient associated with branch points of the same type is $a(1-a)-\lambda_i=-\lambda_i^2$, while that associated with branch points of opposite types is $-a(1-a)=-\lambda_i\lambda_j$. Both contributions can therefore be combined into a single expression,
\begin{equation}
\underset{z=t_i}{\operatorname{Res}}
\langle T(z)\rangle_a=
-\sum_{j\neq i}
\frac{\lambda_i\lambda_j}{t_i-t_j}
-\partial_{t_i}\log
\left|\det W^{(\alpha)}(a)\right|.\label{residueofT}
\end{equation}
We have thus expressed all the residues entirely in terms of explicit functions of the branch points and logarithmic derivatives of the determinant of the period matrix, without evaluating the individual coefficients $A_{pl}$.

\acknowledgments

We thank Claude and ChatGPT for their substantial assistance with the calculations carried out in this work.




\end{document}